\pdfoutput=1
\documentclass[11pt,a4paper]{article}
\usepackage[T1]{fontenc}
\usepackage[utf8]{inputenc}
\usepackage{lmodern}
\usepackage[margin=2.54cm]{geometry}
\usepackage{amsmath,amssymb}
\usepackage{graphicx}
\graphicspath{{figures/}}
\usepackage{booktabs}
\usepackage{array}
\usepackage{tabularx}
\usepackage{caption}
\usepackage[super,sort&compress,comma]{natbib}
\usepackage{xcolor}
\usepackage{tikz}
\usetikzlibrary{positioning,arrows.meta,calc}
\usepackage[hidelinks]{hyperref}
\usepackage{authblk}

\usepackage{placeins}
\usepackage{fancyvrb}
\fvset{fontsize=\footnotesize}

\newcommand{\AUCGTFull}{0.885}

\newcommand{\AUCVFBPFull}{0.866}
\newcommand{\AxisBreakMM}{130}
\newcommand{\CalcCropMM}{20}
\newcommand{\CfgBreastFraction}{0.85}
\newcommand{\CfgDetCols}{384}
\newcommand{\CfgDetRows}{752}
\newcommand{\CfgDicomPedestalDn}{400}
\newcommand{\CfgDmDownsample}{2}

\newcommand{\CfgDoseFractionsA}{0.5}
\newcommand{\CfgDoseFractionsB}{0.25}
\newcommand{\CfgDoseFractionsC}{0.1}
\newcommand{\CfgDownsample}{4}
\newcommand{\CfgElectronicNoiseElectrons}{5200}
\newcommand{\CfgExposedMinDn}{800}
\newcommand{\CfgFieldMarginPx}{16}
\newcommand{\CfgHalfAngleDeg}{25}
\newcommand{\CfgLesionRadiusMm}{2.5}
\newcommand{\CfgMaskThreshold}{0.08}
\newcommand{\CfgMinCounts}{0.5}
\newcommand{\CfgNativePixelMm}{0.085}
\newcommand{\CfgNoiseDN}{61}
\newcommand{\CfgNumViews}{25}

\newcommand{\CfgRingPxA}{30}
\newcommand{\CfgRingPxB}{120}
\newcommand{\CfgSartDepthMarginSlices}{8}
\newcommand{\CfgSartIterations}{10}
\newcommand{\CfgSartSubsets}{5}
\newcommand{\CfgSddMm}{650}
\newcommand{\CfgSeed}{42}
\newcommand{\CfgSidMm}{600}
\newcommand{\CfgVolCols}{336}
\newcommand{\CfgVolRows}{408}
\newcommand{\CorrFBPvsVFBP}{0.916}

\newcommand{\CorrFBPvsVFBPMin}{0.899}

\newcommand{\CorrFBPvsVFBPsd}{0.008}
\newcommand{\CorrVFBPDense}{0.535}

\newcommand{\CorrVFBPFatty}{0.457}
\newcommand{\CorrVFBPHetero}{0.536}

\newcommand{\CorrVFBPRef}{0.523}
\newcommand{\CorrVFBPRefHi}{0.568}
\newcommand{\CorrVFBPRefLo}{0.435}

\newcommand{\CorrVFBPScattered}{0.510}

\newcommand{\DeltaFattyOld}{20.807}

\newcommand{\DeltaOldDense}{19.765}
\newcommand{\DeltaOldHetero}{20.242}
\newcommand{\DeltaOldScattered}{20.091}
\newcommand{\DeltaPublished}{19.500}
\newcommand{\DeltaScanHi}{20.5}
\newcommand{\DeltaScanLo}{19.0}
\newcommand{\DeltaScanN}{6}

\newcommand{\DeltaZeroDense}{19.48}
\newcommand{\DeltaZeroFatty}{19.47}
\newcommand{\DeltaZeroHetero}{19.48}
\newcommand{\DeltaZeroScattered}{19.48}
\newcommand{\DmCols}{750}
\newcommand{\DmPixelMM}{0.17}
\newcommand{\DmRows}{1{,}500}
\newcommand{\DosePctA}{50}
\newcommand{\DosePctB}{25}
\newcommand{\DosePctC}{10}
\newcommand{\ExDensity}{scattered}
\newcommand{\ExPatient}{1798741181}
\newcommand{\ExcludedReconSlices}{5}
\newcommand{\ExcludedSubject}{208084664}
\newcommand{\FigOnePatient}{1798741181}

\newcommand{\FigSixPatient}{1813867456}
\newcommand{\FigThreeDense}{1848913365}
\newcommand{\FigThreeFatty}{1895149773}
\newcommand{\FigThreeHetero}{1813867456}
\newcommand{\FigThreeScattered}{1798741181}
\newcommand{\FootprintDilatePx}{10}

\newcommand{\LocOffsetRefFatty}{+0.26}
\newcommand{\LocOffsetRefHetero}{+0.20}
\newcommand{\LocOffsetRefScattered}{+0.14}

\newcommand{\LocOffsetSERefDense}{2.58}
\newcommand{\LocOffsetSERefFatty}{0.07}
\newcommand{\LocOffsetSERefHetero}{0.14}
\newcommand{\LocOffsetSERefScattered}{0.08}

\newcommand{\LocOffsetSEVFBPHetero}{0.13}
\newcommand{\LocOffsetSEVFBPScattered}{0.05}

\newcommand{\LocOffsetVFBPHetero}{+0.30}
\newcommand{\LocOffsetVFBPScattered}{+0.16}
\newcommand{\LowThr}{0.02}
\newcommand{\MBMax}{57}
\newcommand{\MBMin}{16}

\newcommand{\MaskEdgeAllDense}{6}
\newcommand{\MaskEdgeAllFatty}{3}

\newcommand{\MaskEdgeLowDense}{52}
\newcommand{\MaskEdgeLowFatty}{31}

\newcommand{\MaskZedgeAllDense}{20}
\newcommand{\MaskZedgeAllFatty}{18}

\newcommand{\MaskZedgeLowDense}{40}
\newcommand{\MaskZedgeLowFatty}{50}

\newcommand{\MassCropMM}{40}
\newcommand{\NCalcs}{7{,}768}
\newcommand{\NControls}{12{,}450}
\newcommand{\NDeltaValues}{4}

\newcommand{\NFatty}{299}
\newcommand{\NFattyNoVFBP}{233}

\newcommand{\NLocPositions}{27{,}969}
\newcommand{\NMaskEdge}{24}
\newcommand{\NMasses}{7{,}751}

\newcommand{\NPatched}{2{,}694}
\newcommand{\NPilot}{384}
\newcommand{\NPilotFatty}{30}
\newcommand{\NPilotFattyMasses}{60}

\newcommand{\NRegen}{8}
\newcommand{\NSANoControl}{5}

\newcommand{\NSPFewMasses}{14}

\newcommand{\NScaleTest}{8}

\newcommand{\NTciaSubjects}{2{,}994}
\newcommand{\NTest}{322}

\newcommand{\NTrain}{2{,}349}

\newcommand{\NTuneVal}{4}
\newcommand{\NVFBP}{2{,}760}

\newcommand{\NVal}{322}

\newcommand{\NValidated}{2{,}993}
\newcommand{\NativeDetCols}{1{,}500}
\newcommand{\NativeDetRows}{3{,}000}
\newcommand{\NativeRowsDense}{1{,}130}
\newcommand{\NativeRowsFatty}{1{,}624}
\newcommand{\NativeRowsHetero}{1{,}148}
\newcommand{\NativeRowsScattered}{1{,}421}
\newcommand{\Nkeys}{29}
\newcommand{\NoiseBinRatioFifty}{0.980}
\newcommand{\NoiseBinRatioTen}{0.992}
\newcommand{\NoiseBinRatioTwentyFive}{0.985}
\newcommand{\NoiseMax}{1.03}
\newcommand{\NoiseMeanMax}{0.968}
\newcommand{\NoiseMeanMin}{0.912}
\newcommand{\NoiseMin}{0.83}
\newcommand{\NoiseRegenDiff}{\ensuremath{-}0.001}
\newcommand{\NoiseRegenDiffSD}{0.008}
\newcommand{\Npatients}{2{,}993}

\newcommand{\NtestVFBP}{294}

\newcommand{\OffxC}{\ensuremath{-}0.203}

\newcommand{\PSNRFBPFullBase}{18.34}

\newcommand{\PatchCheckMaxRel}{0.31}
\newcommand{\PatchCheckMeanRel}{0.039}
\newcommand{\PatchCheckN}{3}

\newcommand{\PctVFBPFatty}{22}

\newcommand{\PhotonsMax}{89{,}851}
\newcommand{\PhotonsMedian}{72{,}780}
\newcommand{\PhotonsMin}{46{,}185}
\newcommand{\PixelMM}{0.34}

\newcommand{\SARTIterations}{4}

\newcommand{\SDNRBgW}{25}

\newcommand{\SDNRCoreW}{9}
\newcommand{\SDNRCoreZ}{3}

\newcommand{\SDNRCtrlGTFull}{\ensuremath{-}0.010}

\newcommand{\SDNRMassRef}{0.77}

\newcommand{\SatMax}{\ensuremath{5.6\times10^{-4}}}
\newcommand{\SatMean}{\ensuremath{3.1\times10^{-4}}}
\newcommand{\ScaleCropCheck}{\ensuremath{2.0\times10^{-4}}}
\newcommand{\ScaleMarginMassDense}{0.262}
\newcommand{\ScaleMarginMassFatty}{0.179}

\newcommand{\ScaleStoredDense}{1.345}
\newcommand{\ScaleStoredFatty}{1.219}

\newcommand{\ScaleUncroppedFatty}{1.002}

\newcommand{\ScaleUncroppedScattered}{1.001}
\newcommand{\SigmaEMax}{50.9}
\newcommand{\SigmaEMin}{44.3}
\newcommand{\SizeGB}{97.5}
\newcommand{\SlicesDense}{38}
\newcommand{\SlicesFatty}{62}
\newcommand{\SlicesHetero}{47}
\newcommand{\SlicesScattered}{57}
\newcommand{\TVAlpha}{0.1}
\newcommand{\UNetBatch}{8}
\newcommand{\UNetChannels}{32}
\newcommand{\UNetCrop}{256}
\newcommand{\UNetDepth}{4}
\newcommand{\UNetLR}{0.001}
\newcommand{\UNetSlicesPerPatient}{16}
\newcommand{\UNetSteps}{30{,}000}
\newcommand{\UNetTrainPatients}{600}
\newcommand{\UNetTrainPerDensity}{150}
\newcommand{\UNetValPSNRFinal}{35.59}
\newcommand{\UNetValPSNRInput}{27.73}
\newcommand{\UNetValPatients}{40}

\newcommand{\UNetWD}{0.0001}
\newcommand{\ValQuarterMC}{0.118}
\newcommand{\ValQuarterOurs}{0.113}
\newcommand{\ViewResAll}{0.071}
\newcommand{\ViewResDense}{0.091}
\newcommand{\ViewResFatty}{0.063}
\newcommand{\ViewResHetero}{0.078}
\newcommand{\ViewResScattered}{0.066}
\newcommand{\ViewScale}{1.252}
\newcommand{\ZoffFattyOld}{\ensuremath{-}1.20}
\newcommand{\ZseFattyOld}{0.12}

\newcommand{\ZshiftDeepAll}{\ensuremath{-}0.036}

\newcommand{\ZshiftDense}{\ensuremath{-}0.020}
\newcommand{\ZshiftFatty}{\ensuremath{-}0.028}
\newcommand{\ZshiftHetero}{\ensuremath{-}0.019}
\newcommand{\ZshiftKmax}{4}
\newcommand{\ZshiftMiddleAll}{\ensuremath{-}0.063}

\newcommand{\ZshiftNDense}{35}
\newcommand{\ZshiftNFatty}{7}
\newcommand{\ZshiftNHetero}{126}
\newcommand{\ZshiftNScattered}{126}
\newcommand{\ZshiftOldDense}{\ensuremath{-}0.242}
\newcommand{\ZshiftOldHetero}{\ensuremath{-}0.801}
\newcommand{\ZshiftOldScattered}{\ensuremath{-}0.651}

\newcommand{\ZshiftSDDense}{0.007}

\newcommand{\ZshiftScattered}{\ensuremath{-}0.024}
\newcommand{\ZshiftShallowAll}{+0.104}
\newcommand{\ZshiftShallowDense}{+0.169}

\newcommand{\FigThreeCropMM}{20}
\newcommand{\ViewResMinAngHi}{16.7}
\newcommand{\ViewResMinAngLo}{14.6}

\title{\textbf{VICTRE-Paired: a multi-dose breast tomosynthesis dataset for low-dose reconstruction, denoising and lesion detection}}

\author[1,2]{Yusuf Talha Ba\c{s}ak\thanks{Corresponding author: \texttt{basaky21@itu.edu.tr}}}
\author[1,2]{Mehmet Ozan \"{U}nal}
\author[2]{Metin Erta\c{s}}
\author[1,2]{\.{I}sa Y{\i}ld{\i}r{\i}m}
\affil[1]{Istanbul Technical University, Electronics and Communication Engineering Department, Istanbul, Turkey}
\affil[2]{Istanbul Technical University, Biomedical Imaging and AI Lab, Istanbul, Turkey}
\date{}

\begin{document}
\maketitle

\section*{Abstract}
The development and evaluation of low-dose digital breast tomosynthesis (DBT) reconstruction methods require
projection data acquired at different dose levels and corresponding full-dose reference images of the same breast.
However, publicly available datasets meeting these requirements are scarce.
In this study, we introduce VICTRE-Paired, a dataset developed by extending the FDA's Virtual Imaging Clinical Trial
for Regulatory Evaluation (VICTRE), originally designed to compare the lesion detection performance of DBT and digital
mammography.
For each of \Npatients{} virtual breast phantoms representing four breast density classes, we converted the original
\CfgNumViews{} Monte Carlo projections into line integrals and established the acquisition geometry required for image
reconstruction. Using the original screening dose as the full dose, we simulated additional projections at 50\,\%,
25\,\%, and 10\,\% of this dose by modelling quantum and electronic noise. We reconstructed a full-dose reference volume
for each phantom using OS-SART and paired it with the corresponding projection data at all four dose levels.
The dataset also includes digital mammograms at each dose level, lesion and control locations, and the original
VICTRE filtered back-projection reconstructions for \NVFBP{} phantoms. Technical validation assessed the consistency of
the acquisition geometry, the simulated noise characteristics, and the spatial alignment of the reference volumes.
VICTRE-Paired provides a common framework for developing and comparing conventional, supervised, and self-supervised
DBT reconstruction methods across different dose levels and for investigating the effects of dose reduction on mass
detectability.

\section*{Background \& Summary}

Digital breast tomosynthesis (DBT) reconstructs images parallel to the detector from several X-ray projections
acquired over a limited angular range, which reduces the tissue overlap that can hide or mimic a lesion in
mammography\cite{sechopoulos2013a}. In screening, adding DBT to digital mammography has increased cancer detection and
reduced recall rates\cite{friedewald2014}.

Although DBT has advantages over mammography, it also has limitations that motivate research on reconstruction, since
the small number of projections acquired over a limited angular range leaves the data incomplete and makes
reconstruction an ill-posed problem. The reconstructed images therefore have high resolution parallel to the detector
but low resolution in depth, that is, in the direction perpendicular to the detector, and they contain out-of-plane
blur\cite{sechopoulos2013b}. Another important limitation is the dose. When DBT is acquired in addition to two-view
mammography, the mean glandular dose of the examination is about twice that of mammography alone\cite{svahn2015}.
Lowering the dose of the DBT acquisition would reduce this burden, but it increases the noise in the projections and
reconstructed images.

Several groups of reconstruction methods address these limitations. Regularised iterative reconstruction models the
acquisition and adds prior knowledge about the image, which improves image quality from incomplete and noisy
data\cite{sidky2009,das2011,ertas2013}. More recently, deep learning has been used for
reconstruction\cite{moriakov2019} and for reducing the noise of reconstructed images\cite{gao2021}. Self-supervised
methods learn from noisy measurements alone and do not need high-quality target images, which makes them attractive
at low dose. However, they have mostly been adapted to computed tomography (CT)\cite{hendriksen2020,unal2024}.
Supervised methods, in contrast, learn from pairs of low-dose and higher-quality images. In DBT, they have been
trained on simulated phantom data\cite{moriakov2019} or on phantom acquisitions at paired doses\cite{gao2021}.

The results of learned methods depend on the data on which they are trained and tested, and most DBT studies use their
own data, so their results are difficult to compare. Shared datasets for DBT reconstruction research, with projections
at several doses and a reference image, are difficult to acquire and scarce. Moreover, public clinical DBT collections
mainly provide reconstructed images. The largest of them contains more than 20,000 volumes but no
projections\cite{buda2021}. On the other hand, low-dose CT research addresses the same lack of data with shared datasets of clinical,
simulated and measured projections\cite{mccollough2017,moen2021,leuschner2021,dersarkissian2019,kiss2023}, on which
different methods can be tested with the same data\cite{eulig2024}. These CT datasets do not cover the limited-angle
geometry of DBT, and to our knowledge, no comparable dataset is available for DBT.

For DBT studies, one of the largest openly available sources of projection data is the Virtual Imaging Clinical Trial
for Regulatory Evaluation (VICTRE) of the U.S. Food and Drug Administration (FDA)\cite{badano2018}. VICTRE is an in
silico imaging trial. It compares DBT with digital mammography entirely by computer simulation, with computer models in
place of the patients, the imaging system and the radiologists. It simulates a DBT screening platform with Monte Carlo
photon transport\cite{badal2009} and images several thousand computational breast phantoms\cite{graff2016}. Lesions
are inserted in some of these phantoms, and the others contain no lesions. The phantoms belong to four breast density
classes, namely dense, heterogeneously dense, scattered fibroglandular and fatty. The images produced in the trial are
publicly available from The Cancer Imaging Archive (TCIA), a public repository of medical
images\cite{clark2013,victre_tcia}. For each phantom, TCIA provides the simulated DBT projections, a digital mammogram
and, for most phantoms, the image reconstructed in the trial. The positions of the inserted lesions are provided in a
separate repository\cite{victre_github}. VICTRE data and simulation tools have also been used to create other
datasets, but these were designed for lesion segmentation\cite{alfaro2025} and detection\cite{wiedeman2025}, not for
reconstruction.

VICTRE itself was not designed for reconstruction research either. It was designed for a reader study, in which a
computer model of a radiologist detects the lesions in the simulated images to compare DBT with mammography. Some of the
information that reconstruction research needs is therefore missing or needs further processing. The projections are raw
detector values with a constant offset, and no flat-field image is provided, so they cannot be converted directly into
the line integrals that reconstruction algorithms use. The position of the reconstructed volume relative to the
detector is given only in the trial's reconstruction code, and without it a forward model places the volume at an
incorrect depth position. Moreover, the trial's reconstructed images are on an arbitrary intensity scale and are
missing for most fatty phantoms, so they cannot serve as a quantitative reference for each phantom. Finally, although
the projections are provided, no forward model of the acquisition is provided for reconstruction purposes.

\begin{table}[!tp]
\centering
\small
\caption{\textbf{VICTRE-Paired adds what reconstruction research needs to the data released by the VICTRE trial.}
Each row is a task. The middle column states what the VICTRE release on TCIA and GitHub provides for this task, and
the right column what VICTRE-Paired provides. The checks of the stored data are reported in Technical Validation.}
\label{tab:victre}
\renewcommand{\arraystretch}{1.25}
\begin{tabularx}{\textwidth}{>{\raggedright\arraybackslash}p{3.0cm}>{\raggedright\arraybackslash}X>{\raggedright\arraybackslash}X}
\toprule
Task & VICTRE as released & VICTRE-Paired \\
\midrule
Reconstruct from the projections & Raw detector values with an offset and no flat-field image. The geometry is given
only in the trial's reconstruction code. & Line integrals, valid rays and a stored geometry that defines an ASTRA
operator. Forward projection reproduces the Monte Carlo projections up to one gain, and the depth position agrees
with that of the trial. \\
Train a supervised low-dose method & Screening dose only. Low-dose inputs must be simulated by the user. & Full dose
and 50, 25 and 10\,\% dose from a quantum and electronic noise model with $N_0$ and $\sigma_e$ estimated for each
phantom. The added noise is checked in every file. \\
Train a self-supervised or projection-domain method & No line integrals, forward operator or valid-ray information. &
Low-dose projections, the operator and the valid rays in every file. \\
Score against a quantitative reference & Trial FBP (filtered back-projection) on an arbitrary intensity scale, missing for \NFattyNoVFBP{} of
the \NFatty{} fatty phantoms. & OS-SART reference image $x_\mathrm{ref}$ in mm$^{-1}$ with a breast mask for all
\Npatients{} phantoms, and an evaluation protocol. \\
Check that a result does not depend on the reference & At most one reconstruction per phantom. & Two references
from different algorithms on the same voxel grid for \NVFBP{} phantoms. \\
Test lesion detection after reconstruction & Lesion coordinates in separate files, on the grid of the trial's
reconstruction. & Positions mapped to the voxel grid in every file. Masses are separated from control locations with
an AUC (area under the receiver operating characteristic curve) of \AUCGTFull{} in $x_\mathrm{ref}$. \\
Compare with other studies & No splits, protocol or baselines for reconstruction. & Fixed splits of \NTrain,
\NVal{} and \NTest{} phantoms, a validation script and classical and supervised baselines. \\
Study low-dose mammography together with DBT & One mammogram at screening dose. & Mammograms of the same breasts at
the same four doses. \\
\bottomrule
\end{tabularx}
\end{table}

This data descriptor presents VICTRE-Paired, which converts the VICTRE archive into a dataset for DBT reconstruction
research. Table~1 compares VICTRE-Paired with VICTRE in detail, task by task. The reference image
$x_\mathrm{ref}$ in Table~1 is a reconstructed image of the full-dose projections, not the breast phantom
itself, because TCIA does not provide the voxel phantoms and the VICTRE project has published only a few of
them\cite{victre_github}. Like any DBT reconstruction, the reference therefore has low resolution in depth, so a small
structure appears blurred over several neighbouring images. The reference also contains the noise of the full-dose simulation.
Low-dose methods are thus evaluated by how closely they approach a full-dose reconstruction (Usage Notes).

The dataset was checked in several ways (Technical Validation). Projecting $x_\mathrm{ref}$ with the stored geometry
reproduces the Monte Carlo projections of the trial, so the stored geometry is consistent with the data. At every dose, the
variance of the added noise is close to the value that the noise model predicts. Moreover, the depth position of $x_\mathrm{ref}$ agrees with that of the image reconstructed in the trial, on average
to within a few hundredths of the 1\,mm spacing between images. For detection studies, masses remain distinguishable from control locations at the stored positions at every dose,
whereas calcification clusters are too small to be resolved at the pixel size of the dataset.

\section*{Methods}

VICTRE-Paired is produced by one generator script, which processes each phantom in four steps after the source
data have been selected (Fig.~1). The script converts the projections to line integrals, simulates the lower doses,
reconstructs the reference image and writes all arrays of the phantom to one file. Its parameters are stored with the
dataset in \texttt{config.json}, and the geometry constants are listed in Supplementary Table~S1. The following
subsections describe how the source data were selected and how each part of a file is produced.

\begin{figure}[!tp]
\centering
\resizebox{\textwidth}{!}{\input{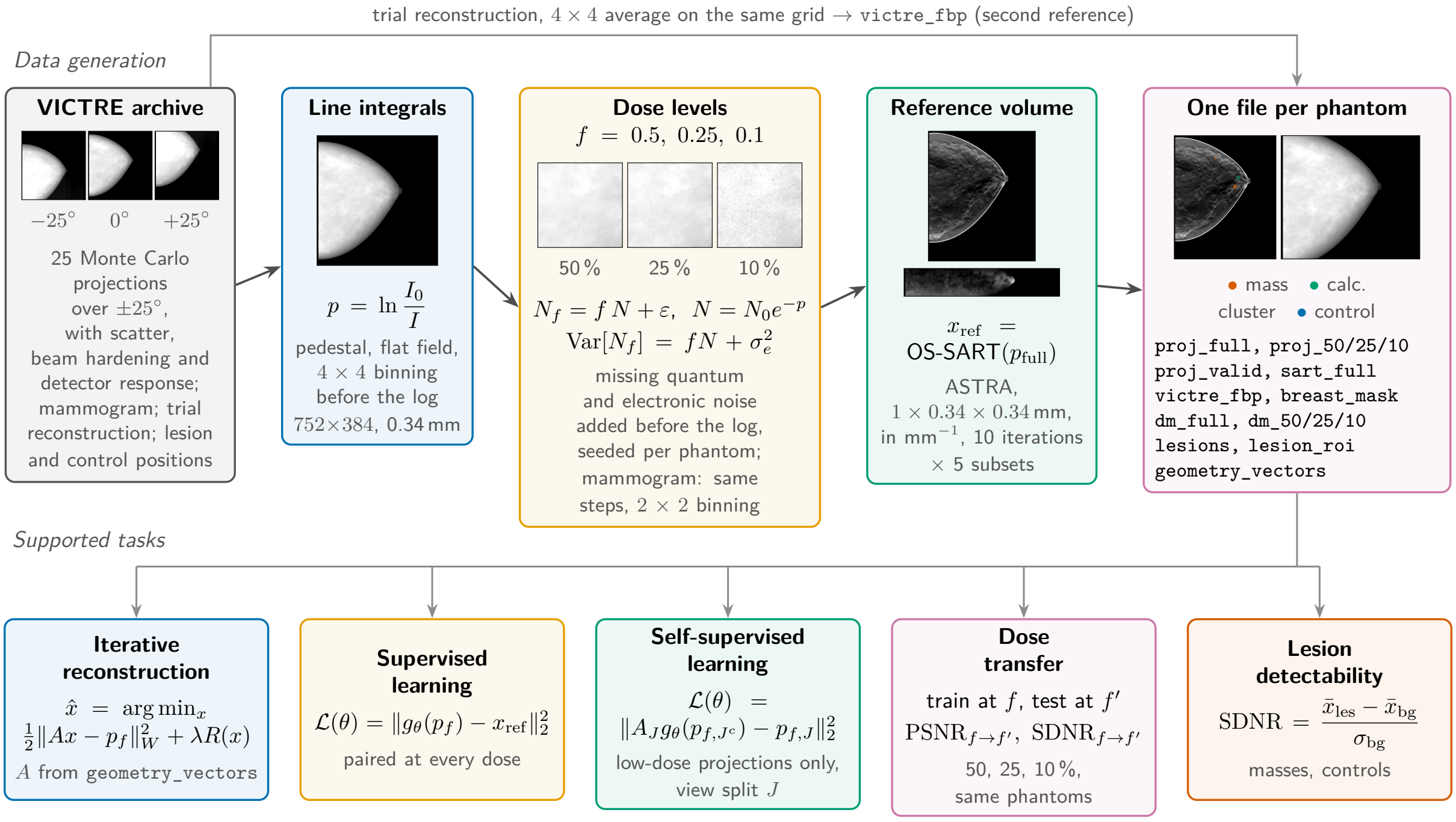}}
\caption{\textbf{Each file is built from the VICTRE data in four steps and supports several reconstruction tasks.}
The top row shows the generation. The Monte Carlo projections are converted to line integrals, the lower doses are
simulated before the logarithm, the reference image $x_\mathrm{ref}$ is reconstructed from the full-dose projections,
and all arrays are written to one file per phantom. Each file also holds the trial's own reconstruction where available, the
mammogram, the lesion table and the geometry. The bottom row shows tasks that the dataset supports, each with a
typical loss or metric. $A$ is the forward operator built from \texttt{geometry\_vectors}, $W$ a statistical
weighting and $J$ a subset of views. The thumbnails are from test phantom \FigOnePatient{} (scattered).}
\end{figure}

\subsection*{Source data and phantom selection}

VICTRE generates computational breast phantoms\cite{graff2016}, compresses each of them as in a mammography
examination and images the compressed breast with a simulated Siemens Mammomat Inspiration DBT system. The imaging is
simulated with MC-GPU, a Monte Carlo code that runs on graphics processing units
(GPUs)\cite{badal2009,badano2018,sharma2019}. Each phantom belongs to one of four density classes, which are called
dense, heterogeneous, scattered and fatty in this paper. Throughout the paper, a phantom means one virtual patient of
the trial, and its identifier is stored under the key \texttt{patient}.

The trial divides the phantoms into two groups. About two thirds of them contain inserted lesions, namely up to four
spiculated masses and four clusters of microcalcifications, and are called signal-present phantoms. The others
contain no lesions and are called signal-absent phantoms. For each signal-absent phantom, the trial lists
lesion-free positions in the breast, called control locations. In a detection task, the lesion positions of the
signal-present phantoms serve as positive examples and the control locations as negative examples, so that a method
can be tested on whether it tells the two apart. The dataset is derived entirely from computational phantoms and
simulations, so no human participants or patient data were involved and no ethical approval was required.

For each phantom, three series of images are downloaded from TCIA\cite{victre_tcia} through its application
programming interface. These are the \CfgNumViews{} DBT projections, the digital mammogram and the trial's own
reconstruction, which the trial produced with filtered back-projection (FBP)\cite{badano2018} and which TCIA stores as the series ``DBT
slices''. The positions of the lesions and control locations are taken from the location files of the
trial\cite{victre_github}. A phantom is included when TCIA provides all of its projections and its mammogram and when
the location files contain an entry for it. The trial's own reconstruction is not available for all phantoms, so it is
not required for inclusion. Where it is available, however, its number of slices must match the density class, so
that it can be placed on the voxel grid of the dataset. Of the \NTciaSubjects{} TCIA subjects, \Npatients{} meet
these criteria and are included. The one excluded subject, \ExcludedSubject{} (fatty), has projections and a
mammogram, but the reconstruction provided for it has \ExcludedReconSlices{} slices instead of \SlicesFatty.

The phantoms are divided into training, validation and test splits by a fixed rule. A preliminary version of this
dataset with \NPilot{} phantoms was built while the processing steps were being developed and tested. These
\NPilot{} phantoms (256 training, 64 validation and 64 test) keep the split they had in that version, so that no model trained on the preliminary version has
seen a test phantom of this dataset. The remaining phantoms are shuffled within each combination of density class and
signal status with a fixed random seed (\CfgSeed), so that the splits can be reproduced exactly. They are then
assigned in a repeating pattern of eight training, one validation and one test phantom. This gives \NTrain{}
training, \NVal{} validation and \NTest{} test phantoms, and each split has nearly the same proportions of density
classes and signal status.

\subsection*{Projections and mammograms}

Reconstruction algorithms use line integrals $p=\ln(I_0/I)$, where $I$ is the intensity measured behind the breast
and $I_0$ the intensity that the same detector pixel would measure without the breast. The projections provided by
the trial cannot be used in this form directly. They are raw detector values in digital numbers (DN), the integer
units of the detector output, and the detector adds a constant offset to every pixel. No image without the breast,
called a flat-field image, is provided, so $I_0$ has to be estimated from the projections themselves. Moreover, the
collimator, which limits the X-ray beam, leaves parts of the detector unexposed, and these parts must not be used in
reconstruction. Each projection is therefore converted in the steps below, all of which work on the full-resolution
(native) detector of $\NativeDetRows\times\NativeDetCols$ pixels of \CfgNativePixelMm\,mm.

The first step finds the part of the detector that the beam reaches, called the exposed field. Unexposed pixels keep
values close to the detector offset, so the exposed field is taken as the pixels above \CfgExposedMinDn\,DN. Holes
inside this region are filled, and the region is then shrunk by \CfgFieldMarginPx{} pixels so that the oblique edges
of the collimator are excluded. The next step separates the breast from the air around it. Inside the exposed field,
X-rays that reach the detector without passing through the breast give the highest values. Their level, called the
air level, is taken as the 90th percentile of the exposed field, that is, the value below which 90\,\% of its pixels
lie. The breast attenuates the beam, so the signal in its shadow is lower than in the air. The breast is therefore taken as the
largest connected region whose values lie below \CfgBreastFraction{} times the air level.

The constant offset of \CfgDicomPedestalDn\,DN, which the detector adds to every pixel and which does not come from
the X-rays, is then subtracted. Values that fall below 1\,DN after this subtraction are set to 1\,DN, so that the
logarithm is defined. Because no flat-field image is available, $I_0$ is estimated from the air near the breast. For
each view, it is the median signal in a ring \CfgRingPxA{} to \CfgRingPxB{} pixels outside the breast, within the
exposed field. The thresholds and distances in these steps are fixed parameters of the generator
(\texttt{config.json}). They were set while the processing was being developed, by comparing reconstructions of the
converted projections with the trial's own reconstruction, and they were not tuned for any reconstruction method.

The intensities are then averaged over blocks of $\CfgDownsample\times\CfgDownsample$ native pixels (binning), and the
logarithm is taken afterwards. The order matters because the logarithm is not linear. The logarithm of a noisy
intensity is on average lower than the logarithm of its mean, so line integrals computed before averaging would
overestimate the attenuation, most of all in dense regions where few photons arrive. Averaging first reduces the noise
and therefore this bias. Negative line integrals, which occur where noise raises the intensity above $I_0$, are set to
zero. The binned projections are zero-padded at the end of each axis to $\CfgDetRows\times\CfgDetCols$ pixels of \PixelMM\,mm. Outside the
breast footprint, which is the breast region enlarged by \FootprintDilatePx{} native pixels, only air is imaged, so the
line integrals there are also set to zero. The array \texttt{proj\_valid} marks the binned pixels that lie entirely
within the exposed field. The rays that reach these pixels are called valid rays below, and only valid rays are used
in the reconstruction of the reference image.

The digital mammogram is a single craniocaudal (CC) view of the same compressed breast on the same detector. It is
processed in the same way with $\CfgDmDownsample\times\CfgDmDownsample$ binning, which gives $\DmRows\times\DmCols$
pixels of \DmPixelMM\,mm.

\subsection*{Dose levels}

The trial simulates each DBT acquisition at the dose of a screening examination. The spectra, exposures and detector
model of each density class are described in the trial publications\cite{badano2018,sharma2019}. The trial reports a
mean glandular dose of the DBT acquisition of 1.09\,mGy for dense and 1.66\,mGy for fatty breasts\cite{badano2018}. The projections
converted from these simulations are called the full-dose projections below. The lower doses are simulated from the
full-dose projections and were not simulated separately with Monte Carlo. Because the full-dose projections already
contain the quantum and electronic noise of the trial, only the additional noise that a lower-dose acquisition would
have is added to them. The additional noise is added to the intensities before the logarithm operator is applied, as
in earlier tomosynthesis dose studies\cite{svalkvist2010}.

Let $p$ be the full-dose line integral of a binned pixel, $N_0$ the photon count of that pixel without the breast and
$\sigma_e$ the standard deviation of the electronic noise in photons. The full-dose count $N=N_0e^{-p}$ then has a
variance of $N+\sigma_e^2$. An acquisition at dose fraction $f$ would have a mean of $fN$ and a variance of
$fN+\sigma_e^2$. Scaling the full-dose counts by $f$ already gives a variance of $f^2(N+\sigma_e^2)$, so zero-mean
Gaussian noise with a variance of
\begin{equation*}
f(1-f)\,N+(1-f^2)\,\sigma_e^2
\end{equation*}
is added to $fN$. With $N_f$ the resulting count, the low-dose line integral is
\begin{equation*}
p_f=\ln\!\left(\frac{fN_0}{\max(N_f,\CfgMinCounts)}\right),
\end{equation*}
where the maximum keeps the count at or above \CfgMinCounts{} photons. Unlike the full-dose line integrals, negative
values of $p_f$ are not set to zero. Noise is added only within the breast
footprint, so outside it the line integrals are zero at every dose.

The noise model needs two parameters for each phantom, $N_0$ and $\sigma_e$. The photon count $N_0$ is estimated from
the noise that is already present in the full-dose projections. For quantum noise, the variance of a line integral is
approximately $\operatorname{Var}(p)\approx1/(N_0e^{-p})$, so $N_0$ follows from the variance and $p$ of each pixel.
The variance of a pixel is estimated from the difference between the pixel and the mean of its four neighbours. For
independent pixels of unit variance, this difference has a variance of $1+4/16=1.25$, because the pixel contributes 1
and the mean of its four neighbours contributes $1/4$. The squared difference is therefore divided by 1.25 to give the
variance of a single pixel. These local estimates are themselves noisy, so they are averaged over a window of
$9\times9$ pixels. Only pixels within the breast footprint shrunk by six pixels are used, so that the edge of the
breast, where $p$ changes quickly, does not enter the estimate. $N_0$ is the median of the resulting estimates. Two
biases act on this estimate in opposite directions. Neglecting the electronic noise biases $N_0$ downwards, whereas
detector blur, which correlates neighbouring pixels, biases it upwards. $N_0$ is therefore an effective photon count.

The electronic noise is not estimated from the images. MC-GPU adds \CfgElectronicNoiseElectrons{} electrons r.m.s.
per native pixel\cite{victre_github}, which corresponds to \CfgNoiseDN\,DN through the gain of the DICOM files, the
standard file format of medical images. This value is converted to photons per binned pixel with the measured air
signal and $N_0$. Across the dataset, $N_0$ ranges from \PhotonsMin{} to \PhotonsMax{} (median \PhotonsMedian) and
$\sigma_e$ from \SigmaEMin{} to \SigmaEMax{} photons. Each dose level receives its own noise realisation from a
random generator seeded by the phantom identifier, so that the noise can be reproduced exactly. The mammograms are
processed with the same model, using their own $N_0$ and $\sigma_e$.

To check the noise model against a full simulation, the sample phantom of the VICTRE pipeline\cite{victre_github}
was also simulated with MC-GPU at full and 25\,\% dose while this dataset was being built. These projections are not
part of the dataset. The noise model was applied to the full-dose projections, and the 25\,\% projections from the
model and from the Monte Carlo simulation were reconstructed with the same FBP. In the arbitrary units of this FBP,
the standard deviation of the noise was \ValQuarterOurs{} and \ValQuarterMC{}, respectively. The noise model thus
reproduced 96\,\% of the noise of the Monte Carlo simulation.

\subsection*{Acquisition geometry}

A forward model needs the positions of the X-ray source and of the detector for each projection. The geometry stored
in each file gives these positions for the acquisition of the trial. Each projection is acquired with the source at
a different angle, and a projection together with its source position is called a view. The distance from the source
to the detector is \CfgSddMm\,mm, and the distance from the source to the centre of rotation is \CfgSidMm\,mm. The
source moves along an arc of radius \CfgSidMm\,mm around the centre of rotation, and the \CfgNumViews{} views are
acquired at angles uniformly spaced over $\pm\CfgHalfAngleDeg^\circ$. The detector is stationary. The source moves in
the plane of the chest-wall edge of the detector, and the beam is collimated towards the nipple.

Each file stores the source and detector vectors of all views (\texttt{geometry\_vectors}), which define this
geometry, and the position and size of the reconstructed volume in millimetres (\texttt{volume\_box\_mm}). The vectors
follow the \texttt{cone\_vec} format of the ASTRA toolbox\cite{vanaarle2016}, a library for tomographic projection and
reconstruction on GPUs. Coordinates are in millimetres, with the centre of rotation at the origin. The $x$ axis runs
along the scan direction, $y$ from the chest wall towards the nipple and $z$ towards the source. The source of view
$i$, at angle $\theta_i$, lies at $(\CfgSidMm\sin\theta_i,\,-w/2,\,\CfgSidMm\cos\theta_i)$. Here $w$ is the width of
the detector from the chest wall to the nipple, which is \CfgDetCols{} binned pixels of \PixelMM\,mm, so the source
lies above the chest-wall edge of the detector. The detector centre lies at $(0,0,-(\CfgSddMm-\CfgSidMm))$, and each
binned detector pixel measures \PixelMM\,mm along $x$ and $y$.

The volume is a grid of $S\times\CfgVolRows\times\CfgVolCols$ voxels of $1\times\PixelMM\times\PixelMM$\,mm. Each
slice of the volume is an image parallel to the detector. The number of 1\,mm slices $S$ equals the depth of the trial's own reconstruction for the density class, which is \SlicesDense, \SlicesHetero, \SlicesScattered{} and
\SlicesFatty{} slices for the dense, heterogeneous, scattered and fatty classes, respectively. In the direction from
the chest wall to the nipple, the grid starts at the chest wall. Along the scan direction, it starts at the first row
of the trial's reconstruction grid, shifted by \OffxC\,mm, which is less than one voxel. The trial's grid spans
\NativeRowsDense, \NativeRowsHetero, \NativeRowsScattered{} and \NativeRowsFatty{} native rows for the four classes,
respectively, so the voxel grid extends beyond it in this direction. The stored geometry includes the small shift, so
$x_\mathrm{ref}$ and forward projections with the stored geometry are consistent (Technical Validation). The trial's
lesion coordinates do not include it, which adds a sub-voxel error to the approximate lesion positions (Usage Notes).

In depth, the bottom of the grid lies $\Delta=\DeltaPublished$\,mm above the detector surface in every density class.
The trial's reconstruction code places the breast 20.0\,mm above the detector\cite{victre_github}, and $\Delta$ is
this height minus 0.5\,mm, which is half the thickness of the protective cover. Technical Validation confirms this
value with an independent measurement. Fig.~2a,b shows the geometry, and Supplementary Table~S1 lists the constants.

\begin{figure}[!tp]
\centering
\includegraphics[width=\textwidth]{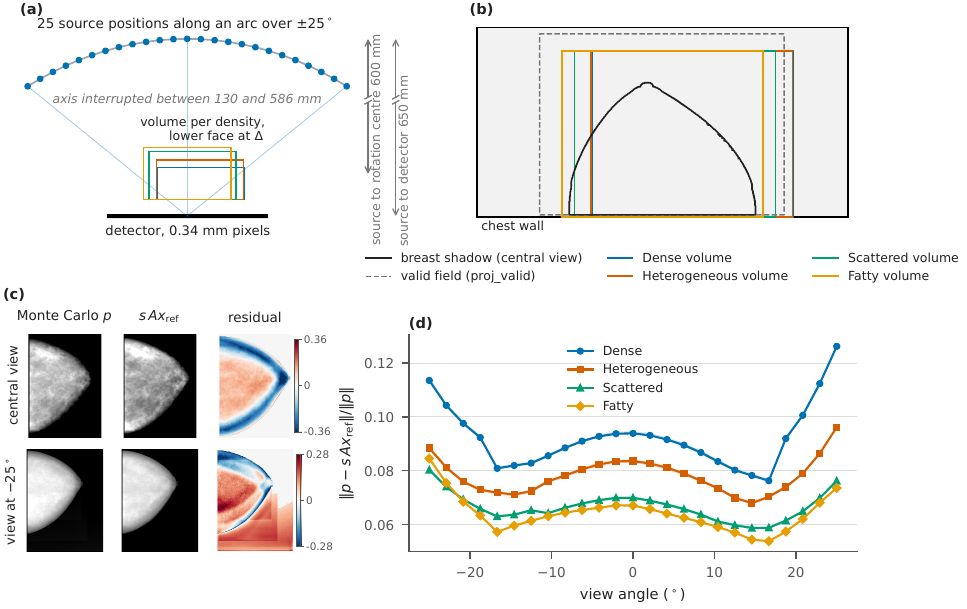}
\caption{\textbf{Projecting $x_\mathrm{ref}$ with the stored geometry reproduces the Monte Carlo projections after
one gain per phantom.} (a) Side view with the \CfgNumViews{} source positions along an arc over $\pm\CfgHalfAngleDeg^\circ$, the
detector and the volume of each density class, whose bottom lies $\Delta$ above the detector. The vertical axis is
interrupted between \AxisBreakMM\,mm and the source positions. (b) Top view with the detector, the valid detector region (\texttt{proj\_valid}), the breast
shadow of one scattered phantom in the central view and the volume footprints. The chest wall is at the bottom.
(c) Monte Carlo projection $p$, forward projection $s\,Ax_\mathrm{ref}$ and their difference in line-integral units for the central view and
the $-\CfgHalfAngleDeg^\circ$ view of one scattered test phantom. (d) Relative residual
$\lVert p-s\,Ax_\mathrm{ref}\rVert/\lVert p\rVert$ over valid rays for each view, shown as the median and interquartile
range over the test phantoms of each density class. The interquartile ranges are narrower than the lines.}
\end{figure}

\subsection*{Reference image}

The reference image $x_\mathrm{ref}$ is reconstructed from the full-dose projections with the ordered-subset
simultaneous algebraic reconstruction technique (OS-SART)\cite{andersen1984,wang2004}, implemented with the
\texttt{SIRT3D\_CUDA} algorithm of ASTRA. In each file it is stored under the name \texttt{sart\_full}, after the
algorithm that produced it. OS-SART divides the \CfgNumViews{} views into \CfgSartSubsets{} interleaved subsets and
updates the image once for each subset, and the reconstruction runs \CfgSartIterations{} such iterations. It starts
from zero, keeps all values non-negative and ignores the invalid rays.

With a limited angular range, iterative reconstruction spreads part of the attenuation beyond the breast in
depth, both towards the source and towards the detector. If the reconstructed volume ended exactly at the
grid, this spread attenuation would collect in the top and bottom slices and make them too bright. The volume is
therefore reconstructed with \CfgSartDepthMarginSlices{} extra slices of 1\,mm above and below the grid, and these
slices are removed afterwards. They contain no tissue, only attenuation that the reconstruction has spread there.
The result is stored in mm$^{-1}$ without normalisation. Because the attenuation in the removed slices is missing from
$x_\mathrm{ref}$, its voxel values are not exact attenuation coefficients, and its projection accounts for about four
fifths of the measured line integrals (Technical Validation).

Image metrics are computed within a breast mask (\texttt{breast\_mask}), so that the air around the breast does not
affect them. A voxel belongs to the mask when it meets two criteria. One criterion uses the projections. No ray that
reaches the detector outside the breast may pass through the voxel, and more than half of the maximum number of valid
rays must pass through it. Both conditions are evaluated by back-projecting the corresponding detector regions. The
other criterion uses $x_\mathrm{ref}$. After $x_\mathrm{ref}$ is smoothed over $5\times5$ voxels within each slice,
its value must exceed \CfgMaskThreshold{} times its 99.5th percentile within the region defined by the projections.
Each criterion alone would keep some voxels of air, which would inflate the metrics, so the mask is their
intersection.

The final value of $\Delta$ was set after the dense, heterogeneous and scattered phantoms had already been generated
with earlier values (Technical Validation). For these phantoms, $x_\mathrm{ref}$, the breast mask and the volume
extent, which all depend on $\Delta$, were therefore recomputed from the stored 16-bit full-dose projections. The other
arrays of these files do not depend on $\Delta$ and were not changed.

The reference image $x_\mathrm{ref}$ is the primary reference because it is in mm$^{-1}$ and is available for every
phantom. The trial's own reconstruction, in contrast, is on an arbitrary intensity scale and is missing for most fatty
phantoms, so it is kept as a second reference.

\subsection*{Second reference}

Where TCIA provides the trial's own reconstruction, it is placed on the voxel grid of $x_\mathrm{ref}$ as a second
reference. Its slices are read in the order of their instance numbers in the DICOM files and averaged over blocks of
$\CfgDownsample\times\CfgDownsample$ pixels. Native rows left over by this averaging are dropped, and the result is
zero-padded to the \CfgVolRows{} rows of the grid. Its depth already equals $S$, so no resampling in depth is needed. To keep
the files small, it is stored as \texttt{victre\_fbp} in 16-bit integers after division by its maximum. This maximum is
stored in \texttt{victre\_fbp\_scale}, and the fraction of source voxels at the largest 16-bit value in
\texttt{victre\_fbp\_saturated}. The second reference is available for \NVFBP{} phantoms. For the remaining
\NFattyNoVFBP{} phantoms, all of them fatty, TCIA provides no reconstruction. Their \texttt{victre\_fbp} array is
empty, and the field \texttt{victre\_fbp\_present} records that the second reference is not available.

\subsection*{Lesions and controls}

The location files of the trial give each lesion or control location as pixel coordinates $(X,Y)$ within a slice of
the trial's own reconstruction, together with the slice index $Z$. The pixel coordinates refer to the native pixel
size of \CfgNativePixelMm\,mm.
Following the trial's code for regions of interest\cite{victre_github}, these positions are mapped to the voxel grid
as row $=X/\CfgDownsample$, column $=Y/\CfgDownsample$ and slice $=Z$, with rows and columns kept fractional. In the
location files of the signal-present phantoms, lesion numbers 0 to 3 are calcification clusters and 4 to 7 are masses.
The positions listed for the signal-absent phantoms are control locations. The table \texttt{lesions} stores the
slice, row, column, lesion number and type of each position, with type 1 for a mass, 0 for a calcification cluster
and $-1$ for a control location.

In addition, the array \texttt{lesion\_roi} marks a sphere of \CfgLesionRadiusMm\,mm radius around each position. This
radius matches the nominal mass diameter of 5\,mm in VICTRE\cite{badano2018}, and the same radius is used for
the calcification clusters and the control locations. The spheres only mark where the lesions are and do not follow
their shape, so they are not segmentations of the lesions.

The stored \NMasses{} masses, \NCalcs{} calcification clusters and \NControls{} control locations account for all
\NLocPositions{} entries of the location files for the included phantoms. Not every phantom has the full set of
positions. Among the signal-present phantoms, \NSPFewMasses{} list fewer than four masses. One of them lists none
because its entry in the location files lists no positions, and it is also the only phantom with fewer than four calcification clusters.
Among the signal-absent phantoms, \NSANoControl{} list no control locations. The lesion table of each file shows which
positions are present.

\subsection*{File assembly}

Each phantom is written to one compressed NumPy\cite{harris2020} archive. Projections and mammograms are stored as
16-bit floating-point values, whose relative rounding error of about $5\times10^{-4}$ is far below the noise, and
volumes as 32-bit floating-point values. The generator can resume an interrupted run, and it writes each file in a
single step so that no file is left incomplete. A manifest lists each phantom with its split, density class, signal
status, number of slices, number of lesions, $N_0$, $\sigma_e$, availability of \texttt{victre\_fbp} and file size.

\section*{Data Records}

The dataset is deposited at Hugging Face\cite{dataset}. It consists of \Npatients{} files, one per
phantom, each named by the phantom identifier. A file takes \MBMin{} to \MBMax\,MB (\SizeGB\,GB in total), and its
size grows with the thickness of the compressed breast, from the dense to the fatty class. The phantom files are
stored in one folder per split, next to four files that describe the whole dataset.
\begin{Verbatim}
train/<phantom>.npz   val/<phantom>.npz   test/<phantom>.npz
manifest.csv   config.json   validation.md   preview.png
\end{Verbatim}
\begin{sloppypar}\noindent
The file \texttt{manifest.csv} has one row per phantom, so that subsets can be selected without opening the phantom
files. Its columns are \texttt{patient}, \texttt{density}, \texttt{signal\_present}, \texttt{split},
\texttt{slices}, \texttt{lesions}, \texttt{photons\_per\_pixel}, \texttt{electronic\_sigma}, \texttt{victre\_fbp},
\texttt{victre\_fbp\_saturated} and \texttt{size\_mb}. The \texttt{lesions} column counts the masses and calcification
clusters of a phantom but not its control locations, because control locations are not lesions, and the \texttt{density} column takes the values \texttt{dense}, \texttt{hetero},
\texttt{scattered} and \texttt{fatty}. The file \texttt{config.json} holds the generation parameters. The file
\texttt{validation.md} holds the output of the validation script on the full dataset, which includes the file
checks, the noise check and the OS-SART and filtered back-projection baselines against $x_\mathrm{ref}$. The file
\texttt{preview.png}, written by the same script, shows one signal-present phantom per density class, with projections, reconstructed images and mammograms at full and low dose and the stored lesion positions. Table~2 lists the \Nkeys{} fields of a phantom file, and Table~3 gives the composition of each split by
density class. Fig.~3 shows one example per density class, and Fig.~4 summarises the composition of the dataset.
\end{sloppypar}

\begin{table}[!tp]
\centering
\small
\caption{\textbf{Each phantom is stored as one compressed \texttt{.npz} file holding 29 fields.} The file key \texttt{patient} is the VICTRE phantom identifier. $S$ is the number of 1\,mm slices (38, 47, 57 and 62 for the dense, heterogeneous, scattered and fatty classes).}
\label{tab:schema}
\resizebox{\textwidth}{!}{%
\begin{tabular}{@{}lll>{\raggedright\arraybackslash}p{0.13\textwidth}>{\raggedright\arraybackslash}p{0.36\textwidth}l@{}}
\toprule
Key & Shape & dtype & Unit & Description & Available \\
\midrule
\texttt{proj\_full} & $(25, 752, 384)$ & float16 & line integral & DBT projections at the trial's dose & all \\
\texttt{proj\_50} & $(25, 752, 384)$ & float16 & line integral & projections at 50\,\% of that dose & all \\
\texttt{proj\_25} & $(25, 752, 384)$ & float16 & line integral & at 25\,\% & all \\
\texttt{proj\_10} & $(25, 752, 384)$ & float16 & line integral & at 10\,\% & all \\
\texttt{proj\_valid} & $(25, 752, 384)$ & bool & -- & valid rays, without the collimator edges & all \\
\texttt{sart\_full} & $(S, 408, 336)$ & float32 & mm$^{-1}$ & reference $x_\mathrm{ref}$, OS-SART of \texttt{proj\_full} & all \\
\texttt{breast\_mask} & $(S, 408, 336)$ & bool & -- & projection hull and reference threshold & all \\
\texttt{victre\_fbp} & $(S, 408, 336)$ or $(0,0,0)$ & uint16 & trial units & the trial's reconstruction on the same grid, second reference; value$/65535\times$scale & where provided \\
\texttt{victre\_fbp\_scale} & () & float32 & -- & maximum of the source volume (trial units), $\texttt{victre\_fbp}/65535\times$scale, 0 when absent & all \\
\texttt{victre\_fbp\_present} & () & bool & -- & read before \texttt{victre\_fbp} & all \\
\texttt{victre\_fbp\_saturated} & () & float32 & -- & fraction of source voxels at the uint16 ceiling, 0 when absent & all \\
\texttt{dm\_full} & $(1500, 750)$ & float16 & line integral & mammogram at the trial's dose & all \\
\texttt{dm\_50} & $(1500, 750)$ & float16 & line integral & mammogram at 50\,\% & all \\
\texttt{dm\_25} & $(1500, 750)$ & float16 & line integral & at 25\,\% & all \\
\texttt{dm\_10} & $(1500, 750)$ & float16 & line integral & at 10\,\% & all \\
\texttt{dm\_valid} & $(1500, 750)$ & bool & -- & valid pixels of the mammogram & all \\
\texttt{lesions} & $(n, 5)$ & float32 & voxel; code & slice, row, column, lesion number, type (1 mass, 0 calc. cluster, $-1$ control), $n$ can be 0 & all \\
\texttt{lesion\_roi} & $(S, 408, 336)$ & uint8 & -- & approximate labels: 0 background, 1 calc. cluster, 2 mass, 3 control & all \\
\texttt{geometry\_vectors} & $(25, 12)$ & float32 & mm & ASTRA \texttt{cone\_vec}, one row per view & all \\
\texttt{volume\_box\_mm} & $(6)$ & float32 & mm & volume extent $x_0,x_1,y_0,y_1,z_0,z_1$ & all \\
\texttt{voxel\_mm} & $(3)$ & float32 & mm & voxel size (slice, row, column) & all \\
\texttt{dose\_fractions} & $(3)$ & float32 & -- & the three dose fractions (0.5, 0.25, 0.1) & all \\
\texttt{photons\_per\_pixel} & () & float32 & photons & full-dose photons per binned pixel $N_0$, from the image noise & all \\
\texttt{electronic\_sigma} & () & float32 & photons & electronic noise s.d. $\sigma_e$ & all \\
\texttt{dm\_photons\_per\_pixel} & () & float32 & photons & same, mammogram & all \\
\texttt{dm\_electronic\_sigma} & () & float32 & photons & same, mammogram & all \\
\texttt{patient} & () & str & -- & VICTRE phantom identifier & all \\
\texttt{density} & () & str & -- & dense, hetero, scattered or fatty & all \\
\texttt{signal\_present} & () & bool & -- & true if the phantom contains inserted lesions & all \\
\bottomrule
\end{tabular}}
\end{table}

\begin{table}[!tp]
\centering
\small
\caption{\textbf{The dataset holds 2{,}993 phantoms in fixed training, validation and test splits.} Phantoms are counted as signal present / signal absent. Masses and calcification clusters are the lesions inserted in the signal-present phantoms, and controls are the lesion-free control positions in the signal-absent phantoms. \texttt{victre\_fbp} counts the phantoms for which TCIA provides the trial's own reconstruction. All counts are read from the dataset files.}
\label{tab:composition}
\resizebox{\textwidth}{!}{%
\begin{tabular}{llrrrrrrr}
\toprule
Split & Density & Phantoms & Slices & Masses & Calc. clusters & Controls & \texttt{victre\_fbp} & Size (GB) \\
\midrule
Train & Dense & 145 / 79 & 8{,}512 & 571 & 576 & 939 & 224 & 3.5 \\
 & Heterogeneous & 618 / 330 & 44{,}556 & 2{,}469 & 2{,}472 & 3{,}911 & 948 & 23.8 \\
 & Scattered & 618 / 330 & 54{,}036 & 2{,}468 & 2{,}472 & 3{,}926 & 948 & 38.9 \\
 & Fatty & 150 / 79 & 14{,}198 & 599 & 600 & 948 & 49 & 10.4 \\
 & \textit{all} & 1{,}531 / 818 & 121{,}302 & 6{,}107 & 6{,}120 & 9{,}724 & 2{,}169 & 76.5 \\
\midrule
Validation & Dense & 22 / 13 & 1{,}330 & 88 & 88 & 146 & 35 & 0.5 \\
 & Heterogeneous & 81 / 45 & 5{,}922 & 324 & 324 & 539 & 126 & 3.2 \\
 & Scattered & 81 / 45 & 7{,}182 & 323 & 324 & 540 & 126 & 5.2 \\
 & Fatty & 22 / 13 & 2{,}170 & 88 & 88 & 143 & 10 & 1.6 \\
 & \textit{all} & 206 / 116 & 16{,}604 & 823 & 824 & 1{,}368 & 297 & 10.5 \\
\midrule
Test & Dense & 22 / 13 & 1{,}330 & 88 & 88 & 156 & 35 & 0.5 \\
 & Heterogeneous & 81 / 45 & 5{,}922 & 324 & 324 & 518 & 126 & 3.2 \\
 & Scattered & 81 / 45 & 7{,}182 & 321 & 324 & 540 & 126 & 5.2 \\
 & Fatty & 22 / 13 & 2{,}170 & 88 & 88 & 144 & 7 & 1.6 \\
 & \textit{all} & 206 / 116 & 16{,}604 & 821 & 824 & 1{,}358 & 294 & 10.5 \\
\midrule
\textbf{Total} &  & 1{,}943 / 1{,}050 & 154{,}510 & 7{,}751 & 7{,}768 & 12{,}450 & 2{,}760 & 97.5 \\
\bottomrule
\end{tabular}}
\end{table}

The arrays follow fixed conventions. Volumes and masks are indexed by (slice, row, column), with slice 0 nearest the
detector. Projections are indexed by (view, detector row, detector column), with views in acquisition order from
$-\CfgHalfAngleDeg^\circ$ to $+\CfgHalfAngleDeg^\circ$. Detector rows run along the scan direction. Detector column 0
lies at the chest wall, and the column index increases towards the nipple. Projections are stored in the detector
frame and are not resampled onto the volume, and the geometry vectors relate the two frames. The reference
\texttt{sart\_full} is in mm$^{-1}$, and projections and mammograms are line integrals. When the second reference is
present (\texttt{victre\_fbp\_present}), \texttt{victre\_fbp} is converted to the trial's intensity units as
$\texttt{victre\_fbp}/65535\times\texttt{victre\_fbp\_scale}$. Scalar fields load as zero-dimensional arrays, for
example \texttt{str(d["patient"])} and \texttt{float(d["photons\_per\_pixel"])}. The 16-bit arrays should be
converted to 32-bit floating point before any arithmetic. The two lesion codings differ. The table \texttt{lesions}
uses types 1, 0 and $-1$ for a mass, a calcification cluster and a control location, whereas \texttt{lesion\_roi} uses
labels 2, 1 and 3. Where the spheres of two positions overlap, the overlapping voxels carry the label of the position
that is listed later in the lesion table.

A file can be opened with NumPy, and its stored fields define an ASTRA projector directly, as in the following
example.

\noindent\begin{minipage}{\linewidth}
\begin{Verbatim}
import astra, numpy as np
d = np.load("test/1798741181.npz")
S = d["sart_full"].shape[0]
x0, x1, y0, y1, z0, z1 = d["volume_box_mm"]
R, C = d["sart_full"].shape[1:]                               # 408 rows, 336 columns
vol = astra.create_vol_geom(C, R, S, x0, x1, y0, y1, z0, z1)
prj = astra.create_proj_geom("cone_vec", *d["proj_full"].shape[1:], d["geometry_vectors"])
x = np.ascontiguousarray(d["sart_full"].transpose(0, 2, 1))   # ASTRA: (slice, col, row)
sid, sino = astra.create_sino3d_gpu(x, prj, vol)
astra.data3d.delete(sid)
Ax = sino.transpose(1, 0, 2)                                  # (view, row, col)
\end{Verbatim}
\end{minipage}
With an operator built in this way, $Ax_\mathrm{ref}$ agrees with \texttt{proj\_full} on valid rays up to a single
least-squares gain $s$. The median of $s$ over the test phantoms is \ViewScale{} (Technical Validation). The
\texttt{Geometry} class of the generator contains the same calls, together with the OS-SART and filtered
back-projection used for the baselines.

\begin{figure}[!tp]
\centering
\includegraphics[width=\textwidth]{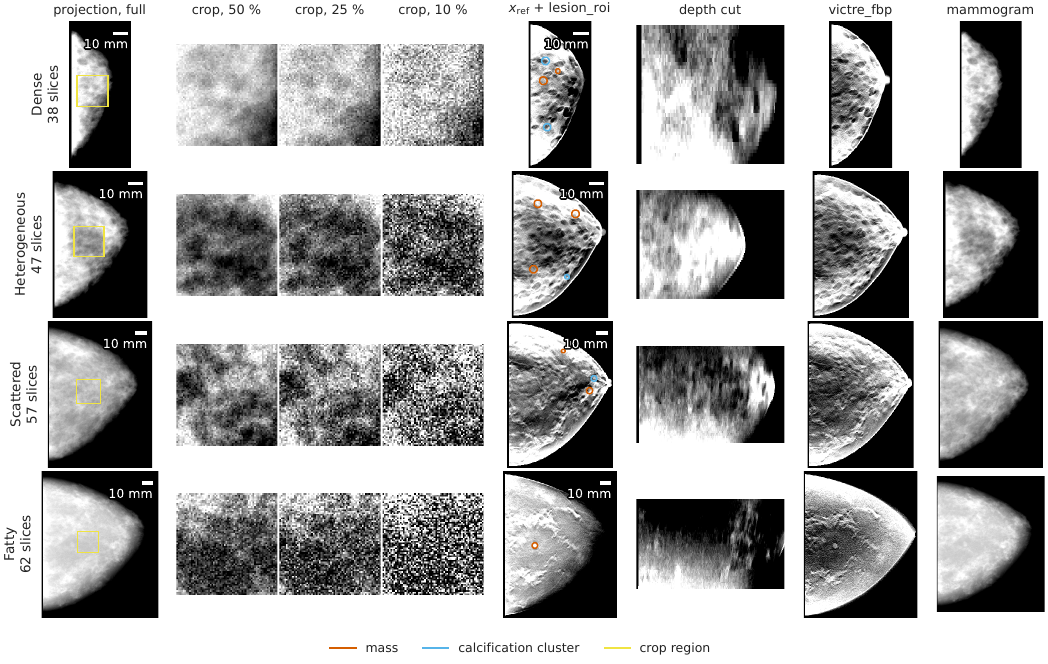}
\caption{\textbf{Each phantom has projections at four doses, up to two reference images on the same grid and a
mammogram.} Each row shows one signal-present test phantom of one density class. From left to right, the columns
show the central full-dose projection with the crop region, the same \FigThreeCropMM\,mm crop at 50, 25 and
10\,\% dose, an $x_\mathrm{ref}$ slice through a mass with the \texttt{lesion\_roi} contours, a depth cut through the
same mass with the 1\,mm slices shown at their true aspect ratio, a \texttt{victre\_fbp} slice and the full-dose
mammogram. Each row uses one display window per image type, taken from the breast interior. The 10\,mm scale bars
on the full projection and the $x_\mathrm{ref}$ slice refer to the object plane. The phantoms are \FigThreeDense,
\FigThreeHetero, \FigThreeScattered{} and \FigThreeFatty.}
\end{figure}

\begin{figure}[!tp]
\centering
\includegraphics[width=\textwidth]{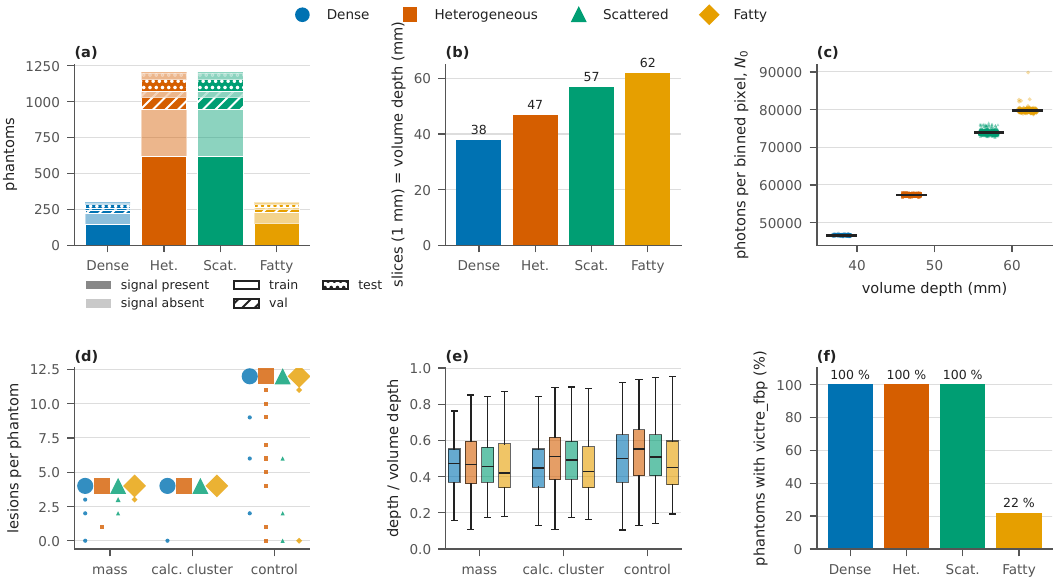}
\caption{\textbf{The splits have nearly the same proportions of density classes and signal status, and volume depth
and photon count differ by density class.} (a) Phantoms per density class, split and signal status. (b) Slices per
density class, equal to the volume depth in mm. (c) Full-dose photons per binned pixel $N_0$ against volume depth.
Black bars mark the medians. (d) Lesions and control locations per phantom by type. The marker area grows with the number of phantoms.
(e) Lesion depth as a fraction of volume depth, from the trial's location files (\NLocPositions{} positions).
(f) Share of phantoms that have \texttt{victre\_fbp}.}
\end{figure}

\section*{Technical Validation}

This section reports the checks that were run on the dataset. They show that the files are complete, that the
geometry is consistent with the data, that the simulated noise follows the model, and that the dataset supports the tasks described in Usage Notes. The
first checks concern the files themselves, namely their integrity, the geometry, the depth position of the reference
and the noise simulation. The section then compares the two references and reports baseline reconstructions, the
visibility of the lesions and a supervised baseline. Unless stated otherwise, all measurements use the \NTest{} test
phantoms and only the voxels within the breast mask described in Methods. Image metrics follow the evaluation protocol
of Usage Notes. Before a reconstructed image is compared with $x_\mathrm{ref}$, a least-squares gain and offset are
fitted within the breast mask, so that images on different intensity scales can be compared. The peak
signal-to-noise ratio (PSNR) and the structural similarity index (SSIM)\cite{wang2004ssim} are then computed on the
window from the 0.5th to the 99.5th percentile of $x_\mathrm{ref}$. Each phantom contributes one value, and results
are reported as mean $\pm$ s.d. over phantoms. Some checks need a full reconstruction for each phantom and were run on a
smaller set of test phantoms. These sets were chosen by a fixed rule, which takes the test phantoms of each density class in
a fixed order and prefers those that have both the second reference and lesions. Each set is named where it is used.

\subsection*{Integrity}

The integrity check tests whether every file is complete and readable. The validation script checked all
\NValidated{} files and found no problems. For each file, it checks that every expected array is present
with the expected data type, number of dimensions and shape. For the second reference, it checks that its four fields
are present and, when it is available, that its scale is positive. It also checks that the second reference has the shape of the volume
when it is available and is empty otherwise. Finally, the script checks that the breast mask is not empty and that
all projection and mammogram values are finite. It does not check the scalar metadata of Table~2. In addition, the
manifest lists each phantom exactly once. The trial's own reconstructions are stored on TCIA as 16-bit integers, so
values above the largest 16-bit value are clipped. In no phantom does this affect more than \SatMax{} of the voxels
(mean \SatMean), so the clipping has a negligible effect on the second reference.

\subsection*{Geometry and forward model}

This check tests whether the stored geometry is consistent with the projections of the trial. If it is, projecting
$x_\mathrm{ref}$ with the stored geometry should reproduce the Monte Carlo projections from which $x_\mathrm{ref}$ was
reconstructed, apart from the physical effects that the forward model does not include. For each test phantom,
$x_\mathrm{ref}$ was therefore projected with the stored geometry, and the result $Ax_\mathrm{ref}$ was compared with
the full-dose projections $p$ over the valid rays. A single gain $s$ per phantom, fitted by least squares, scales
$Ax_\mathrm{ref}$ to $p$, and its origin is explained in the next paragraph. The agreement is measured by the relative
residual $\lVert p-s\,Ax_\mathrm{ref}\rVert/\lVert p\rVert$, which is the size of the remaining difference relative to
the size of the projections. A value of 0 would mean perfect agreement. Fig.~2c shows that the forward projection
reproduces the structures of the Monte Carlo projection, and Fig.~2d shows the residual for each view. The median
relative residual over views and test phantoms is \ViewResAll. For the dense, heterogeneous, scattered and fatty
classes, it is \ViewResDense, \ViewResHetero, \ViewResScattered{} and \ViewResFatty, respectively, so it is slightly
larger in denser breasts. The residual is lowest for the views between $\pm\ViewResMinAngLo^\circ$ and
$\pm\ViewResMinAngHi^\circ$ and highest for the outermost views. Part of the residual comes from physical effects that
the line-integral model does not include, such as scatter, beam hardening, detector blur\cite{sechopoulos2007} and variations of the fluence across the detector,
which the single $I_0$ per view does not model. How
much each of these effects contributes to the residual was not measured.

The fitted gain $s$ has a median of \ViewScale, which means that the projection of $x_\mathrm{ref}$ accounts for about
four fifths of the Monte Carlo line integrals. The missing part is the attenuation that the reconstruction spread into
the extra slices above and below the grid, which were removed after the reconstruction (Methods). To confirm this,
$x_\mathrm{ref}$ was reconstructed again with these extra slices kept for \NScaleTest{} test phantoms, two per density
class, chosen by the rule given above. In these phantoms, the extra slices hold a fraction of \ScaleMarginMassFatty{}
to \ScaleMarginMassDense{} of the reconstructed attenuation. With the extra slices kept, $s$ is
\ScaleUncroppedScattered{} to \ScaleUncroppedFatty, compared with \ScaleStoredFatty{} to \ScaleStoredDense{} for the
stored volumes of the same phantoms. Cropping the extended volume reproduces the stored $x_\mathrm{ref}$ to within a
maximum absolute difference of \ScaleCropCheck\,mm$^{-1}$.

\subsection*{Depth alignment}

The height $\Delta$ sets the depth position of $x_\mathrm{ref}$. Because the trial placed its own reconstruction with
its own geometry, this position can be checked against that of the trial's own reconstruction. Both images were
high-pass filtered within each slice. Slice $z+k$ of $x_\mathrm{ref}$ was then correlated with slice $z$ of
\texttt{victre\_fbp} within the breast for integer shifts $k$ up to $\pm\ZshiftKmax$, and the correlation peak was
refined to a fraction of a slice. A positive offset means that structures lie farther from the detector in
$x_\mathrm{ref}$ than in \texttt{victre\_fbp}. For the dense, heterogeneous, scattered and fatty classes, the offset
is \ZshiftDense, \ZshiftHetero, \ZshiftScattered{} and \ZshiftFatty{} slices, respectively, measured on all
\ZshiftNDense, \ZshiftNHetero, \ZshiftNScattered{} and \ZshiftNFatty{} test phantoms that have the second reference.
Its standard deviation over phantoms is at most \ZshiftSDDense. The offset varies slightly with depth. It is
\ZshiftShallowAll{} slices in the third of the volume nearest the detector and \ZshiftMiddleAll{} and \ZshiftDeepAll{}
slices in the middle and upper thirds.

A second test confirms the value of $\Delta$ taken from the trial's code. For this test, \DeltaScanN{}
test phantoms per class, chosen by the rule given above, were reconstructed with \NDeltaValues{} values of $\Delta$
between \DeltaScanLo{} and \DeltaScanHi\,mm, and the offset was measured for each. A linear fit of the offset against
$\Delta$ gives zero offset at \DeltaZeroDense, \DeltaZeroHetero, \DeltaZeroScattered{} and \DeltaZeroFatty\,mm for the
four classes, respectively, close to the stored \DeltaPublished\,mm. An earlier processing of the archive used
different values of $\Delta$ for each class (\DeltaOldDense, \DeltaOldHetero, \DeltaOldScattered{} and
\DeltaFattyOld\,mm). These values gave offsets of \ZshiftOldDense, \ZshiftOldHetero{} and \ZshiftOldScattered{} slices
for the first three classes. For the fatty class, a measurement based on \NPilotFattyMasses{} masses in
\NPilotFatty{} phantoms of the preliminary version gave \ZoffFattyOld{} $\pm$ \ZseFattyOld{} slices (mean $\pm$ s.e.). With
$\Delta=\DeltaPublished$\,mm, the offsets fall to the values above in every class.

The dense, heterogeneous and scattered phantoms were first generated with the earlier values. For these \NPatched{}
phantoms, $x_\mathrm{ref}$, the mask and the volume extent were therefore recomputed from the stored 16-bit full-dose
projections, which do not depend on $\Delta$. To measure the effect of starting from 16-bit instead of 32-bit values,
\PatchCheckN{} phantoms, one of each recomputed class, were also recomputed from 32-bit projections. This changed
$x_\mathrm{ref}$ by at most \PatchCheckMaxRel\,\% of its 99.5th percentile, with a mean of at most
\PatchCheckMeanRel\,\% per phantom, and left more than 99.99\,\% of the mask voxels unchanged.

The lesions give a further check of depth that does not use either reconstruction as a reference. For each density
class, the contrast of all masses was averaged slice by slice around the slice given in the trial's location files,
and the peak of this profile was located. In $x_\mathrm{ref}$, the peak lies \LocOffsetRefHetero{} $\pm$
\LocOffsetSERefHetero, \LocOffsetRefScattered{} $\pm$ \LocOffsetSERefScattered{} and \LocOffsetRefFatty{} $\pm$
\LocOffsetSERefFatty{} slices from the stored slice for the heterogeneous, scattered and fatty classes, respectively.
In \texttt{victre\_fbp}, it lies \LocOffsetVFBPHetero{} $\pm$ \LocOffsetSEVFBPHetero{} and \LocOffsetVFBPScattered{}
$\pm$ \LocOffsetSEVFBPScattered{} slices from the stored slice for the heterogeneous and scattered classes,
respectively. These values are given as mean $\pm$ s.e. As above, a positive value means that the peak lies farther from the detector than the stored slice,
and the two reconstructions agree in the direction and size of the offset. The value for the dense class is not
reported because its standard error of $\pm$\LocOffsetSERefDense{} slices is larger than the offset itself. Masses most
likely have too little contrast against dense tissue for their averaged profile to show a clear peak.

\subsection*{Noise simulation check}

The noise check tests whether each low-dose array contains the noise that the model prescribes. For each low-dose
array of every file, the validation script measures the variance that was added to the full-dose array. It compares
this measured variance with the variance that the model predicts from the stored $N_0$ and $\sigma_e$. The statistic
is the ratio of the median measured variance to the median predicted variance over the pixels of the array, so an
exact match gives 1. The mean ratio is \NoiseMeanMin{} to \NoiseMeanMax{} across the six low-dose arrays, and
individual files range from \NoiseMin{} to \NoiseMax{} (Supplementary Table~S2). Simulating the noise again for the
same \NRegen{} test phantoms as in the gain check reproduces the stored ratios (difference \NoiseRegenDiff{} $\pm$
\NoiseRegenDiffSD), so the stored arrays match the noise model as implemented. When the pixels are grouped by photon
count, the measured variance follows the prediction over three orders of magnitude, with median ratios of
\NoiseBinRatioFifty, \NoiseBinRatioTwentyFive{} and \NoiseBinRatioTen{} at 50, 25 and 10\,\% dose, respectively
(Fig.~5a). The ratio below 1 for whole arrays is therefore a property of the statistic, which compares medians over
pixels with very different photon counts, and not an error in the stored data. This check confirms the noise
simulation for the stored $N_0$ and $\sigma_e$, but it does not test the estimate of $N_0$ itself.

The added noise is also visible after reconstruction. The noise power spectrum of OS-SART
reconstructions\cite{zhao2008} increases as the dose decreases from 50 to 25 and 10\,\% (Fig.~5b), and the PSNR of
OS-SART against $x_\mathrm{ref}$ decreases with dose in every density class (Fig.~5c). The mammograms show the same
trend (Fig.~5d).

\begin{figure}[!tp]
\centering
\includegraphics[width=\textwidth]{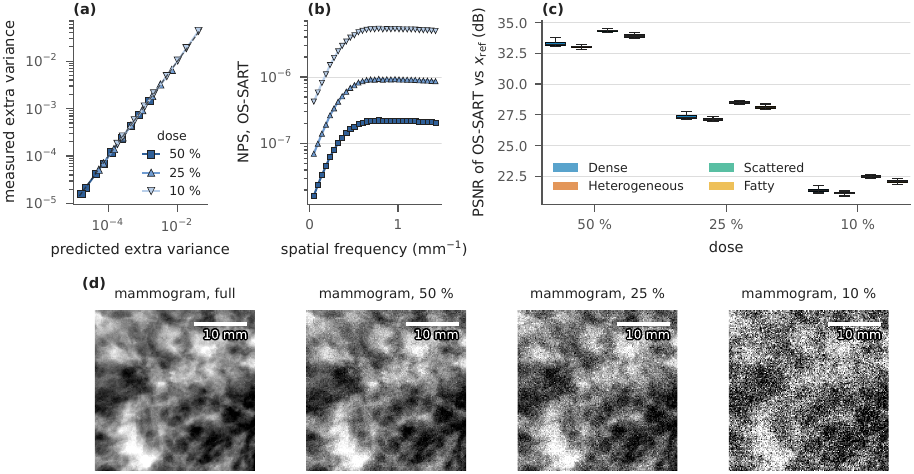}
\caption{\textbf{The added noise variance follows the model prediction, and image quality falls with dose in every
density class.} (a) Measured against predicted extra variance of the low-dose projections, in bins of full-dose
photon count, as the median over test phantoms. The dashed line marks equality. (b) Radial noise power spectrum of
OS-SART at each dose, computed from the difference from the full-dose OS-SART. (c) PSNR of OS-SART against
$x_\mathrm{ref}$ by density class and dose. (d) Central crop of one mammogram at each dose, with one display window
and 10\,mm scale bars.}
\end{figure}

\subsection*{Reference images}

The two references are reconstructions of the same data. \texttt{victre\_fbp} is the trial's FBP\cite{badano2018} of
the same projections from which $x_\mathrm{ref}$ is reconstructed. Because the two images are on different intensity
scales, they are compared by their correlation within the mask. The correlation is \CorrVFBPRef{} on average (range
\CorrVFBPRefLo{} to \CorrVFBPRefHi). For the dense, heterogeneous, scattered and fatty classes, it is \CorrVFBPDense,
\CorrVFBPHetero, \CorrVFBPScattered{} and \CorrVFBPFatty, respectively (Supplementary Fig.~S1). To put these values
into context, a standard FBP with a Hann-windowed ramp filter\cite{feldkamp1984} was applied to the same full-dose
projections. This reconstruction correlates \CorrFBPvsVFBP{} $\pm$ \CorrFBPvsVFBPsd{} with \texttt{victre\_fbp}
(minimum \CorrFBPvsVFBPMin), so the lower correlation between the two references comes from the different
reconstruction algorithms and not from a mismatch of the data.

One property of $x_\mathrm{ref}$ affects metrics computed within the mask. Its low-valued voxels are concentrated at
the edge of the mask. This was measured on \NMaskEdge{} test phantoms, six per density class, chosen by the rule given
above. In these phantoms, \MaskEdgeLowFatty{} to \MaskEdgeLowDense\,\% of the mask voxels with
$x_\mathrm{ref}<\LowThr$\,mm$^{-1}$ lie within two pixels of the mask edge within the slice, compared with
\MaskEdgeAllFatty{} to \MaskEdgeAllDense\,\% of all mask voxels. In depth, \MaskZedgeLowDense{} to
\MaskZedgeLowFatty\,\% of them lie in the outermost tenth of the volume at either end, compared with
\MaskZedgeAllFatty{} to \MaskZedgeAllDense\,\% of all mask voxels. Metrics computed within the mask include these
voxels.

\subsection*{Baseline reconstructions}

To give users reference points, four classical methods were applied to every test phantom at each dose with the
stored geometry. FBP uses a Hann-windowed ramp filter along the scan direction. SART, the simultaneous algebraic reconstruction technique, updates the image after each
single view\cite{andersen1984}, and OS-SART uses the implementation and parameters of $x_\mathrm{ref}$. SART-TV follows
each OS-SART iteration with ten normalised steps that reduce the total variation (TV) within each slice and then sets
negative values to zero. This follows the adaptive steepest descent projection onto convex sets (ASD-POCS)
method\cite{sidky2008}. The step size of SART-TV is $\alpha$ times the size of the preceding OS-SART update. Two
settings were chosen on \NTuneVal{} validation phantoms, one signal-present phantom per class, by the PSNR against
$x_\mathrm{ref}$ at 25\,\% dose. These are the number of passes of SART over all views, which was set to
\SARTIterations, and the step ratio $\alpha$ of SART-TV, which was set to \TVAlpha. Because this choice measures
agreement with the reference, the two settings may favour methods that resemble $x_\mathrm{ref}$. The baselines are
therefore reference points for the dataset and not an optimised comparison.

Each method was applied to the Monte Carlo projections and, for comparison, to synthetic projections. The synthetic
projections are the noise-free projections $Ax_\mathrm{ref}$, without the gain $s$, set to zero where negative and
outside the breast footprint and the valid rays. Noise is then drawn directly at each dose, with a mean of
$fN_0e^{-p}$ and a variance of $fN_0e^{-p}+\sigma_e^2$.

Table~4 and Fig.~6 report the results on the Monte Carlo projections. PSNR and SSIM decrease with dose for every
method. At full dose, FBP reaches \PSNRFBPFullBase\,dB. Full-dose OS-SART is $x_\mathrm{ref}$ itself and is therefore
not listed. Supplementary Table~S3 gives Table~4 for each density class. Table~5 compares the two projection sources
at 25\,\% dose for the same methods and for the U-Net described below. It lists the PSNR against $x_\mathrm{ref}$
under both sources and the correlation with \texttt{victre\_fbp} within the mask. Correlation is used here because
\texttt{victre\_fbp} is on the trial's intensity scale. Under Monte Carlo projections, each low-dose input contains the
full-dose noise from which $x_\mathrm{ref}$ is reconstructed (Usage Notes). Under synthetic projections, the noise is
drawn independently of $x_\mathrm{ref}$. The shared noise raises the PSNR under Monte Carlo projections, so absolute
PSNR values should not be compared between the two sources.

\begin{table}[!tp]
\centering
\small
\caption{\textbf{PSNR against $x_\mathrm{ref}$ falls with dose for every classical reconstruction method.} Monte Carlo projections, test split, $n=322$ phantoms. PSNR (dB, mean $\pm$ s.d. over phantoms) and SSIM (\%) against $x_\mathrm{ref}$ inside the breast mask after a least-squares gain and offset, as in \texttt{dataset\_test.py}. The last column gives the mass SDNR at 25\,\% dose. SART uses 4 passes over single-view subsets and SART-TV a TV step ratio $\alpha=0.1$, both chosen on validation phantoms. Table 5 gives results at 25\,\% dose under synthetic projections and against \texttt{victre\_fbp}.}
\label{tab:classical}
\begin{tabular}{lccccccc}
\toprule
 & \multicolumn{3}{c}{PSNR (dB)} & \multicolumn{3}{c}{SSIM (\%)} & mass SDNR \\
\cmidrule(lr){2-4}\cmidrule(lr){5-7}\cmidrule(lr){8-8}
Method & 50\,\% & 25\,\% & 10\,\% & 50\,\% & 25\,\% & 10\,\% & 25\,\% \\
\midrule
FBP & 18.30 $\pm$ 0.36 & 18.20 $\pm$ 0.36 & 17.83 $\pm$ 0.35 & 81.7 & 70.6 & 49.6 & 0.68 \\
SART & 25.53 $\pm$ 0.49 & 22.94 $\pm$ 0.39 & 19.33 $\pm$ 0.44 & 74.5 & 51.8 & 32.1 & 0.47 \\
OS-SART & 33.66 $\pm$ 0.61 & 27.81 $\pm$ 0.65 & 21.78 $\pm$ 0.63 & 85.7 & 64.2 & 37.8 & 0.61 \\
SART-TV & 35.43 $\pm$ 0.49 & 33.87 $\pm$ 0.83 & 27.61 $\pm$ 2.49 & 87.9 & 84.7 & 63.0 & 0.84 \\
\bottomrule
\end{tabular}
\end{table}

\begin{table}[!tp]
\centering
\small
\caption{\textbf{Classical and supervised baselines at 25\,\% dose under two projection sources.} Test split. Synthetic projections are the noiseless $A x_\mathrm{ref}$ (no gain, clipped at zero, on the breast footprint and valid rays) with noise drawn directly at the dose, mean $fN_0e^{-p}$ and variance $fN_0e^{-p}+\sigma_e^2$. Monte Carlo projections are those of the trial (\texttt{proj\_25}). The table gives the PSNR (dB) against $x_\mathrm{ref}$ and the rank among the methods listed. The last column is the masked correlation with \texttt{victre\_fbp} on the $n=294$ phantoms that include it (no gain or offset needed for a correlation). $^{a}$U-Net trained at 25\,\% on Monte Carlo inputs (Supplementary Table S5).}
\label{tab:source}
\begin{tabular}{lccccc}
\toprule
 & \multicolumn{2}{c}{Synthetic} & \multicolumn{2}{c}{Monte Carlo} & \\
\cmidrule(lr){2-3}\cmidrule(lr){4-5}
Method & PSNR & rank & PSNR & rank & correlation with \texttt{victre\_fbp} \\
\midrule
FBP & 17.69 & 5 & 18.20 & 5 & 0.881 \\
SART & 21.14 & 4 & 22.94 & 4 & 0.486 \\
OS-SART & 22.84 & 3 & 27.81 & 3 & 0.501 \\
SART-TV & 23.56 & 2 & 33.87 & 2 & 0.496 \\
U-Net$^{a}$ & 23.60 & 1 & 35.62 & 1 & 0.508 \\
\bottomrule
\end{tabular}
\end{table}

\begin{figure}[!tp]
\centering
\includegraphics[width=\textwidth]{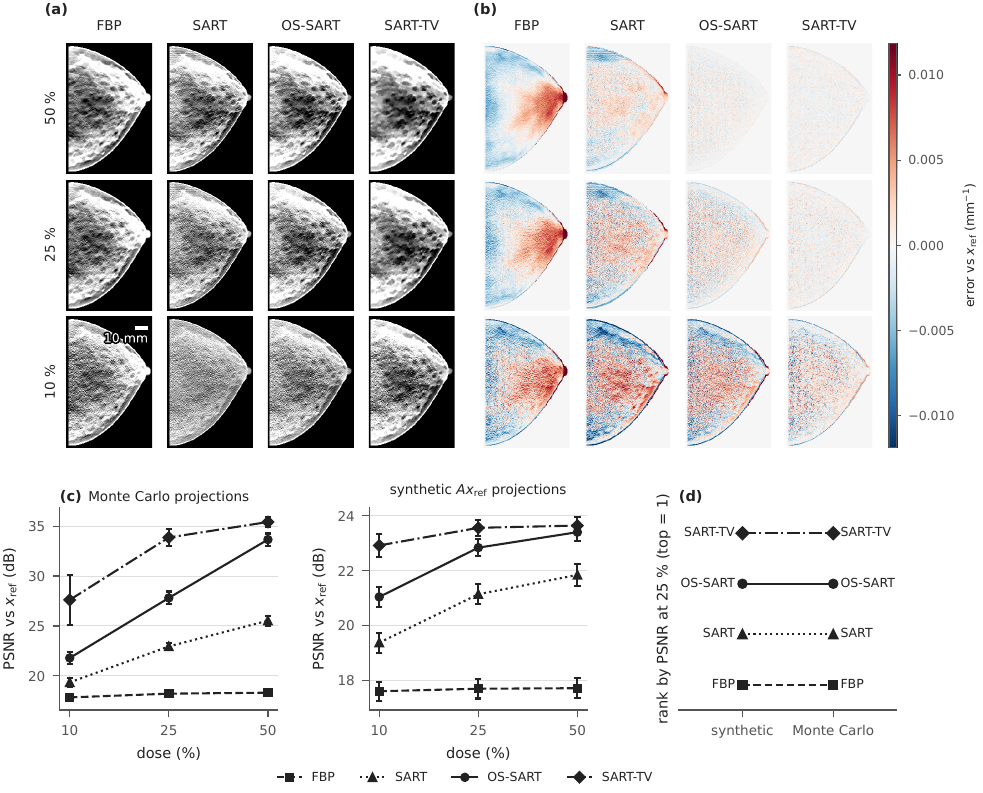}
\caption{\textbf{PSNR against $x_\mathrm{ref}$ falls with dose for every classical reconstruction method.} (a) One
slice of heterogeneous test phantom \FigSixPatient{} for each method and dose, after the gain and offset of the
protocol, with one display window. (b) Difference from $x_\mathrm{ref}$, with one colour scale. (c) PSNR against dose
under Monte Carlo and synthetic projections, as mean $\pm$ s.d. over the test phantoms. The two panels use different
vertical ranges. (d) Rank of the four
classical methods by PSNR at 25\,\% dose under the two projection sources.}
\end{figure}

\subsection*{Lesions}

Detection studies need lesions that are visible at their stored positions. This check therefore measures how visible
the masses and calcification clusters are at these positions in the two references and in each baseline
reconstruction. Fig.~7a,b shows crops around a mass and a calcification cluster. Calcification clusters are not
visible at the \PixelMM\,mm pixel size of the dataset, whose native pixel size is \CfgNativePixelMm\,mm (Supplementary
Fig.~S2). The visibility of a mass is measured by the signal-difference-to-noise ratio (SDNR)\cite{barrett2004}, which
compares the contrast of the mass with the noise of its surroundings. At each stored position, it is the mean of a
$\SDNRCoreZ\times\SDNRCoreW\times\SDNRCoreW$-voxel core minus the mean of a $\SDNRBgW\times\SDNRBgW$ window in the
centre slice, which includes the core, divided by the standard deviation of that window. Masses give an SDNR of
\SDNRMassRef{} in $x_\mathrm{ref}$, and control locations give \SDNRCtrlGTFull. Mass SDNR decreases with dose for
every method (Fig.~7e). Fig.~7c shows the mass contrast in each slice for each method at 25\,\% dose. When masses are
separated from control locations by their SDNR, the area under the receiver operating characteristic curve (AUC) is
\AUCGTFull{} in $x_\mathrm{ref}$ and \AUCVFBPFull{} in \texttt{victre\_fbp} (Supplementary Table~S4). Fig.~7d
summarises the depth offsets reported under Depth alignment.

\begin{figure}[!tp]
\centering
\includegraphics[width=\textwidth]{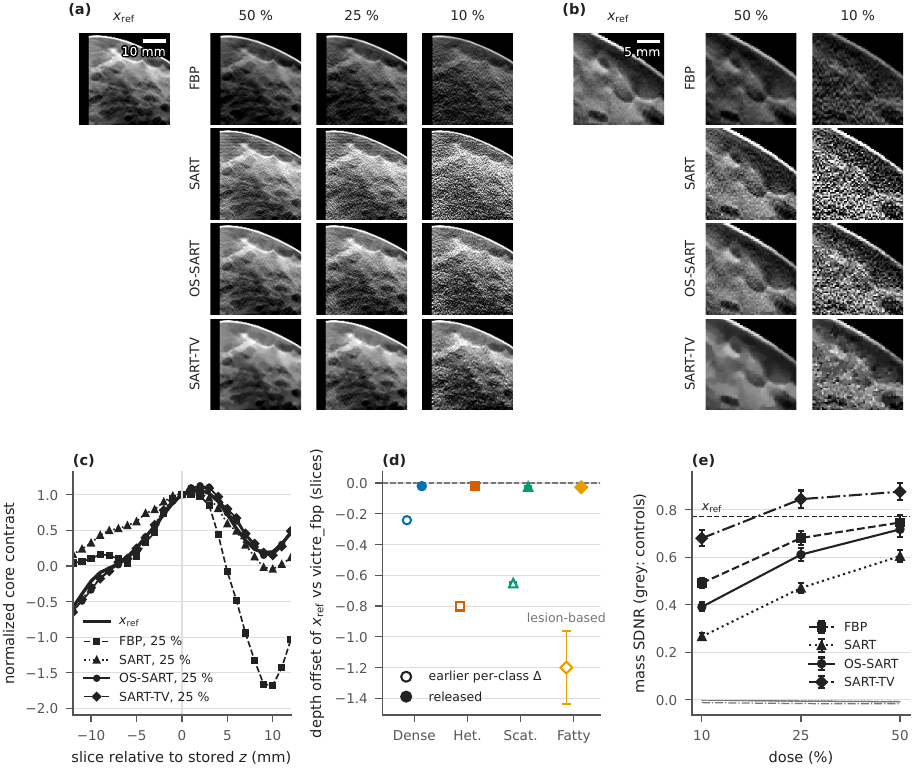}
\caption{\textbf{Masses remain visible at their stored positions for every method and dose, whereas calcification
clusters are not visible at this pixel size.} (a) \MassCropMM\,mm crop centred on a mass, by method and dose, with
$x_\mathrm{ref}$ and one display window. (b) \CalcCropMM\,mm crop centred on a calcification cluster at 50 and
10\,\% dose, with a 5\,mm scale bar. (c) Contrast of the core of one mass against slice at 25\,\% dose. Each curve is
normalised to its value at the stored slice after its distant background is subtracted. (d) Depth offset of
$x_\mathrm{ref}$ relative to \texttt{victre\_fbp} from tissue correlation, per density class, as mean $\pm$ s.d.
The lesion-based fatty value is shown with its 95\,\% confidence interval. Open markers show the earlier values of $\Delta$ for each class, and for fatty the lesion-based measurement on the
preliminary version with $\Delta=\DeltaFattyOld$\,mm. Filled markers show the files of the dataset. (e) Mass SDNR against
dose, as mean and 95\,\% confidence interval. Grey lines show the control locations, and the dashed line shows
$x_\mathrm{ref}$.}
\end{figure}

\subsection*{Supervised baseline}

Finally, a supervised network was trained to show that the training split can be used for supervised learning. A
residual 2D U-Net\cite{ronneberger2015} was trained to map OS-SART slices at 25\,\% dose to $x_\mathrm{ref}$. The
network was implemented in PyTorch\cite{paszke2019}. It has \UNetDepth{} levels and \UNetChannels{} base channels and
uses group normalisation and SiLU activations. It was trained on \UNetSlicesPerPatient{} slices from each of
\UNetTrainPatients{} training phantoms, the first \UNetTrainPerDensity{} of each class in file order. In each phantom,
the slices were evenly spaced among those whose breast mask covers at least half of the largest breast area of any
slice of that phantom. Training used a mean squared error within the mask and the AdamW
optimiser\cite{loshchilov2019}, with a one-cycle learning-rate schedule that peaks at \UNetLR{} and a weight decay of
\UNetWD. It ran for \UNetSteps{} steps on $\UNetCrop\times\UNetCrop$ crops in batches of \UNetBatch{} with random
flips. Inputs and targets were scaled by the 99th percentile of the training targets. Training was monitored on
\UNetValPatients{} validation phantoms, and the final checkpoint is reported. Validation PSNR increased from
\UNetValPSNRInput\,dB for the input to \UNetValPSNRFinal\,dB. On the test split, the network improves on its input at
every dose, including the 50 and 10\,\% doses on which it was not trained (Supplementary Table~S5, Fig.~S3). The
network is not proposed as a new method. It shows what a standard supervised network achieves on this dataset, so
that users have a reference point for their own methods.

\section*{Usage Notes}

These notes give the recommended evaluation protocol, explain how to use the inputs, the forward model and the two
references, and describe the limitations of the dataset.

\textbf{Evaluation protocol.} For results to be comparable across studies, we recommend the evaluation protocol implemented in the validation
script. It applies five steps to each test volume.
\begin{enumerate}
\item Fit a least-squares gain and offset, $a\hat{x}+b$, to \texttt{sart\_full} within \texttt{breast\_mask}. This
allows outputs that are not in mm$^{-1}$ to be compared.
\item Map both volumes with the window from the 0.5th to the 99.5th percentile of \texttt{sart\_full} within the mask,
and clip both to $[0,1]$.
\item Compute PSNR over the mask voxels with a data range of 1.
\item Compute SSIM slice by slice with the default $7\times7$ window of scikit-image\cite{vanderwalt2014} and a data
range of 1. Voxels outside the mask keep their windowed values. Average the
SSIM map over the mask voxels of the slices that contain more than 100 of them.
\item Report both metrics for each phantom and as mean $\pm$ s.d. over phantoms, overall and for each density class.
\end{enumerate}
The settings of a method, such as its hyperparameters, should be chosen on the validation split. The test split
should be used only for the final results, so that these results are not tuned to the test phantoms.

\textbf{Inputs and noise.} Reconstructions from the low-dose projections are not stored, because the \texttt{Geometry} class of the generator
computes an OS-SART reconstruction in a few seconds on a single GPU. Projection-domain methods should leave out the invalid rays, which \texttt{proj\_valid} marks, from any
data-fidelity term. Every projection is zero outside the breast
footprint at every dose, so self-supervised losses should be restricted to the footprint, the pixels where \texttt{proj\_full} is positive. The noise in the input and
in the reference is not independent, because each low-dose projection contains the full-dose noise realisation from
which $x_\mathrm{ref}$ is reconstructed. Differences in PSNR between doses therefore partly reflect this shared noise.
The noise is also signal-dependent. The total variance of a low-dose line
integral is approximately $(fN+\sigma_e^2)/(fN)^2$ per pixel, with $N=N_0e^{-p}$. When training targets are scaled to
$[0,1]$, the input and the target should be scaled with the same window, so that their physical intensities stay
comparable. A method may use \texttt{sart\_full} only for training and scoring, so at test time this window should
not be computed from it. One choice is a fixed window computed from the training split.

\textbf{Supported tasks.} The dataset supports low-dose reconstruction in the image domain and in the projection domain. Because the four dose
levels share the same phantoms and noise model, it also supports transfer between doses. Self-supervised methods can
be trained with the low-dose projections and $A$ alone. Studies with fewer views or a smaller angular range can use a
subset of the \CfgNumViews{} views. The masses and control locations support detection studies, and the mammograms
support studies of mammography, or of mammography and tomosynthesis together, on the same breasts. In addition,
\texttt{victre\_fbp} allows results to be reported against two references on the same phantoms.

\textbf{Forward model.} On the voxel grid, the projection $Ax_\mathrm{ref}$ is
smaller than the Monte Carlo line integrals by the gain $s$ (median \ViewScale), because the reference was cropped
from a deeper reconstruction. Projection-domain comparisons that involve $Ax_\mathrm{ref}$ should therefore either fit
this gain or use a reconstruction that keeps the extra slices. Such a reconstruction extends \texttt{volume\_box\_mm} by
8\,mm below $z_0$ and above $z_1$, with 8 extra slices of 1\,mm at each end.

\textbf{Second reference.} The second reference, \texttt{victre\_fbp}, is on the
trial's intensity scale. Before any comparison voxel by voxel, a gain and offset should be fitted within the mask.
Alternatively, a measure that does not depend on scale, such as the correlation within the mask used here, should be
reported. A method can score higher against a reference of its own family, as FBP does against \texttt{victre\_fbp}
(Table~5). Results against the two references should therefore be reported together. At most \SatMax{} of its source voxels are at the largest 16-bit value. This clipping is present in the
source data and cannot be undone.

\textbf{Lesion depth.} In both references, the mass contrast peaks a fraction of a slice farther from the detector than the slice given in
the trial's location files (Technical Validation). Users who need depth accuracy better than one slice should correct
the trial's coordinates for this offset.

\textbf{Other toolboxes.} The geometry is defined in the \texttt{cone\_vec} convention of ASTRA. It can be converted
for any cone-beam projector that accepts a source position and detector orientation for each view. Projectors that require cubic voxels for this geometry, such as LEAP\cite{kim2023}, can
reconstruct on a $\PixelMM$\,mm grid in depth and average the result to 1\,mm slices.

\textbf{Limitations.} Although VICTRE-Paired supports these tasks, it also has limitations that users should keep in mind. The most
important one concerns the reference. $x_\mathrm{ref}$ is a full-dose reconstruction, not the phantom itself, so it
keeps the blur in depth caused by the limited angular range and the noise of the screening dose. Low-dose results
therefore measure how close a method comes to this reconstruction, not how well it recovers the object. Moreover,
$x_\mathrm{ref}$ is produced with the same OS-SART configuration as the OS-SART baseline, so results can additionally
be reported against \texttt{victre\_fbp}. The second reference, however, is missing for \NFattyNoVFBP{} of the
\NFatty{} fatty phantoms (\PctVFBPFatty\,\% coverage), so results against it rest on few phantoms in the fatty class.

The simulation also limits what the low-dose data can represent. The lower doses are simulated from the full-dose
projections with an effective $N_0$. The added noise is white and does not reproduce the correlation between
neighbouring pixels that the detector gives to the trial's own noise. Scatter is that of the trial's simulation and is
not corrected. All phantoms come from one simulator, one detector and one geometry, so results obtained on this
dataset may differ on clinical systems with other detectors, geometries and processing.

Finally, the lesion labels have limits. Calcification clusters are not visible at the \PixelMM\,mm pixel size of this
dataset, whose native pixel size is \CfgNativePixelMm\,mm. Their positions are stored, but detection studies should
use only the masses, because the calcification clusters are not resolved at this pixel size. The generator can
build files with finer binning from the TCIA data for studies of calcifications. Lesion positions are the trial's
coordinates mapped to the grid and are approximate, and the mammograms have no lesion positions. The depth offset of
$x_\mathrm{ref}$ relative to the trial's own reconstruction is close to zero overall. It reaches \ZshiftShallowDense{}
slices in the third of the volume nearest the detector in the dense class (\ZshiftShallowAll{} over all phantoms), and
its origin was not determined.

\section*{Data availability}

\begin{sloppypar}
The dataset is available at Hugging Face\cite{dataset} under a CC BY 4.0 licence, at
\url{https://huggingface.co/datasets/yusuf-talha/victre-paired} (DOI 10.57967/hf/12225). It is derived from the VICTRE collection on TCIA\cite{victre_tcia}, which is available under the Creative Commons
Attribution 3.0 Unported licence. It also uses the VICTRE location files and code\cite{victre_github}, which are works
of the U.S. Government available under CC0. Users are advised to cite both sources.
\end{sloppypar}

\section*{Code availability}
\begin{sloppypar}

The code is available at \url{https://github.com/itu-biai/victre-paired} under the MIT licence. It
includes the generator (\texttt{dataset\_generate.py}), the validation script (\texttt{dataset\_test.py}), the notebook that
recomputed the reference images of the non-fatty phantoms, the notebooks that produced every figure, table and number
in this paper, and the list of the phantoms of the preliminary version with their splits. The only exception is the Monte Carlo
check of the noise model in Methods, which was run with separate scripts during development. Generation and the baselines require a
CUDA-capable GPU and the ASTRA toolbox\cite{vanaarle2016,vanaarle2015}, and the configuration of each run is stored in
\texttt{config.json}. The software versions used were Python 3.13.18, NumPy 2.4.6, SciPy 1.16.3, ASTRA 2.5.0, PyTorch
2.14.1, scikit-image 0.25.2, pydicom 3.0.2, Matplotlib 3.10.0 and pandas 2.2.3, and the package versions are
also pinned in the \texttt{requirements.txt} file of the repository. The noise is drawn from random generators seeded by the phantom identifier, so rerunning the generator on
the same source data gives exactly the same low-dose arrays. The reference images of the non-fatty phantoms were
recomputed from the 16-bit projections. On the \PatchCheckN{} phantoms checked, a full rerun of the generator differs
from them by at most \PatchCheckMaxRel\,\% of the 99.5th percentile.
\end{sloppypar}

\section*{Acknowledgements}

We thank the VICTRE team at the U.S. Food and Drug Administration for making the trial data and
code publicly available, and The Cancer Imaging Archive for providing access to them.

\clearpage
\setcounter{table}{0}
\setcounter{figure}{0}
\renewcommand{\thetable}{S\arabic{table}}
\renewcommand{\thefigure}{S\arabic{figure}}
\renewcommand{\theHtable}{S\arabic{table}}
\renewcommand{\theHfigure}{S\arabic{figure}}
\captionsetup[table]{name=Supplementary Table}
\captionsetup[figure]{name=Supplementary Fig.}
\makeatletter
\let\supp@origtable\table
\renewcommand{\table}[1][]{\supp@origtable[htp]}
\makeatother
\section*{Supplementary Information}

\subsection*{Supplementary Tables}

\begin{table}[!tp]
\centering
\small
\caption{\textbf{All density classes share one acquisition geometry and the same distance $\Delta$ from the detector to the bottom of the reconstructed volume.} The table lists the acquisition geometry and the reconstruction constants of the dataset.}
\label{tab:S2}
\begin{tabular}{@{}lp{0.6\textwidth}@{}}
\toprule
Quantity & Value \\
\midrule
Views & 25, uniform over $\pm25^\circ$ \\
Source to centre of rotation / detector & 600 / 650 mm \\
Detector & 752 $\times$ 384 binned pixels of 0.34 mm \\
Volume grid & $S \times 408 \times 336$ voxels of 1 $\times$ 0.34 $\times$ 0.34 mm \\
OS-SART for $x_\mathrm{ref}$ & 10 iterations $\times$ 5 subsets, non-negative, 8 extra slices above and below, removed afterwards \\
Dense, slices and $\Delta$ & 38, 19.500 mm \\
Heterogeneous, slices and $\Delta$ & 47, 19.500 mm \\
Scattered, slices and $\Delta$ & 57, 19.500 mm \\
Fatty, slices and $\Delta$ & 62, 19.500 mm \\
$\Delta$ from the trial's code & 20.0 mm breast height minus 0.5 mm (half the thickness of the protective cover), giving 19.500 mm \\
\bottomrule
\end{tabular}
\end{table}

\begin{table}[!tp]
\centering
\small
\caption{\textbf{The added noise variance is close to the model prediction in every low-dose array.} For each low-dose array, the table gives the measured extra variance divided by the variance that the noise model predicts from the stored photon count and electronic noise, so the target value is 1. The ratio uses the median measured and the median predicted variance over the pixels of each file. The check verifies the noise simulation for the stored $N_0$ and $\sigma_e$, but it does not test the estimate of $N_0$ itself. Simulating the noise again gives the same ratios, so the shortfall below 1 comes from the statistic, which compares medians over pixels with very different photon counts, and not from the stored data (Technical Validation).}
\label{tab:S5}
\begin{tabular}{lccc}
\toprule
Array & mean & min & max \\
\midrule
\texttt{proj\_50} & 0.912 & 0.835 & 0.982 \\
\texttt{proj\_25} & 0.948 & 0.882 & 1.002 \\
\texttt{proj\_10} & 0.968 & 0.909 & 1.020 \\
\texttt{dm\_50} & 0.913 & 0.847 & 0.988 \\
\texttt{dm\_25} & 0.931 & 0.869 & 1.021 \\
\texttt{dm\_10} & 0.953 & 0.887 & 1.026 \\
\bottomrule
\end{tabular}
\end{table}

\begin{table}[!tp]
\centering
\small
\caption{\textbf{PSNR against $x_\mathrm{ref}$ falls with dose for every classical reconstruction method in every density class.} The table repeats Table 4 for each density class. PSNR (dB, mean $\pm$ s.d. over phantoms) is computed against $x_\mathrm{ref}$ for Monte Carlo projections of the test split.}
\label{tab:S1}
\begin{tabular}{llccc}
\toprule
Density & Method & 50\,\% & 25\,\% & 10\,\% \\
\midrule
Dense & FBP & 18.55 $\pm$ 0.18 & 18.44 $\pm$ 0.18 & 18.00 $\pm$ 0.17 \\
 & SART & 26.22 $\pm$ 0.13 & 23.15 $\pm$ 0.15 & 19.23 $\pm$ 0.15 \\
 & OS-SART & 33.29 $\pm$ 0.20 & 27.38 $\pm$ 0.21 & 21.37 $\pm$ 0.19 \\
 & SART-TV & 36.50 $\pm$ 0.15 & 32.74 $\pm$ 0.24 & 24.56 $\pm$ 0.26 \\
\midrule
Heterogeneous & FBP & 18.20 $\pm$ 0.13 & 18.08 $\pm$ 0.13 & 17.63 $\pm$ 0.12 \\
 & SART & 25.54 $\pm$ 0.08 & 22.69 $\pm$ 0.07 & 18.92 $\pm$ 0.09 \\
 & OS-SART & 33.03 $\pm$ 0.09 & 27.13 $\pm$ 0.09 & 21.12 $\pm$ 0.09 \\
 & SART-TV & 35.53 $\pm$ 0.06 & 33.18 $\pm$ 0.10 & 25.38 $\pm$ 0.16 \\
\midrule
Scattered & FBP & 18.56 $\pm$ 0.14 & 18.48 $\pm$ 0.14 & 18.16 $\pm$ 0.13 \\
 & SART & 25.66 $\pm$ 0.11 & 23.33 $\pm$ 0.09 & 19.85 $\pm$ 0.09 \\
 & OS-SART & 34.32 $\pm$ 0.07 & 28.51 $\pm$ 0.07 & 22.48 $\pm$ 0.07 \\
 & SART-TV & 35.25 $\pm$ 0.08 & 34.73 $\pm$ 0.07 & 29.63 $\pm$ 0.14 \\
\midrule
Fatty & FBP & 17.49 $\pm$ 0.14 & 17.43 $\pm$ 0.14 & 17.20 $\pm$ 0.13 \\
 & SART & 24.29 $\pm$ 0.13 & 22.26 $\pm$ 0.15 & 19.10 $\pm$ 0.15 \\
 & OS-SART & 33.94 $\pm$ 0.23 & 28.14 $\pm$ 0.22 & 22.07 $\pm$ 0.19 \\
 & SART-TV & 34.63 $\pm$ 0.44 & 34.42 $\pm$ 0.44 & 31.45 $\pm$ 0.43 \\
\bottomrule
\end{tabular}
\end{table}

\begin{table}[!tp]
\centering
\small
\caption{\textbf{At the stored positions, the mass SDNR exceeds the SDNR of the control locations in every volume, and the controls give an SDNR near zero.} The values are computed on the test split. SDNR is the mean of a $3\times9\times9$-voxel core minus the mean of a $25\times25$ window in the centre slice (core included), divided by the s.d. of that window, at each stored position. The AUC compares masses with controls, with a 95\,\% interval from a bootstrap over phantoms. The \texttt{victre\_fbp} row uses the phantoms that include this reconstruction. Calcification clusters are not visible on the 0.34\,mm grid (Fig. 7b, Supplementary Fig. S2). Their positions are stored, but no detectability is reported for them.}
\label{tab:S4}
\begin{tabular}{lcccc}
\toprule
Volume & mass SDNR & control SDNR & AUC [95\,\% CI] & $n$ mass/control \\
\midrule
$x_\mathrm{ref}$ & 0.77 & $-0.010$ & 0.885 [0.868, 0.902] & 821/1358 \\
\texttt{victre\_fbp} & 0.62 & $-0.006$ & 0.866 [0.847, 0.885] & 741/1262 \\
\midrule
OS-SART, 50\,\% & 0.72 & $-0.008$ & 0.885 [0.868, 0.902] & 821/1358 \\
OS-SART, 25\,\% & 0.61 & $-0.006$ & 0.883 [0.865, 0.901] & 821/1358 \\
OS-SART, 10\,\% & 0.39 & $-0.001$ & 0.869 [0.850, 0.887] & 821/1358 \\
FBP, full & 0.77 & $-0.008$ & 0.878 [0.861, 0.896] & 821/1358 \\
FBP, 50\,\% & 0.75 & $-0.008$ & 0.879 [0.861, 0.896] & 821/1358 \\
FBP, 25\,\% & 0.68 & $-0.006$ & 0.880 [0.863, 0.897] & 821/1358 \\
FBP, 10\,\% & 0.49 & $-0.001$ & 0.871 [0.853, 0.889] & 821/1358 \\
\bottomrule
\end{tabular}
\end{table}

\begin{table}[!tp]
\centering
\small
\caption{\textbf{A supervised U-Net trained on the training split improves on its input at every test dose.} A 2D U-Net maps the low-dose OS-SART reconstruction to $x_\mathrm{ref}$. It was trained on the training split with a masked squared error and residual learning. The table gives PSNR (dB) / SSIM (\%) against $x_\mathrm{ref}$ at each test dose for Monte Carlo projections, and the mass SDNR at 25\,\% dose. The input row scores the input of the network on the same phantoms.}
\label{tab:S3}
\begin{tabular}{lcccc}
\toprule
Model & 50\,\% & 25\,\% & 10\,\% & mass SDNR \\
\midrule
OS-SART (input) & 33.66 / 85.7 & 27.81 / 64.2 & 21.78 / 37.8 & 0.61 \\
U-Net, trained at 25\,\% & 37.14 / 91.1 & 35.62 / 88.2 & 32.06 / 78.5 & 0.83 \\
\bottomrule
\end{tabular}
\end{table}

\FloatBarrier
\subsection*{Supplementary Figures}

\begin{figure}[!htp]
\centering
\includegraphics[width=\textwidth]{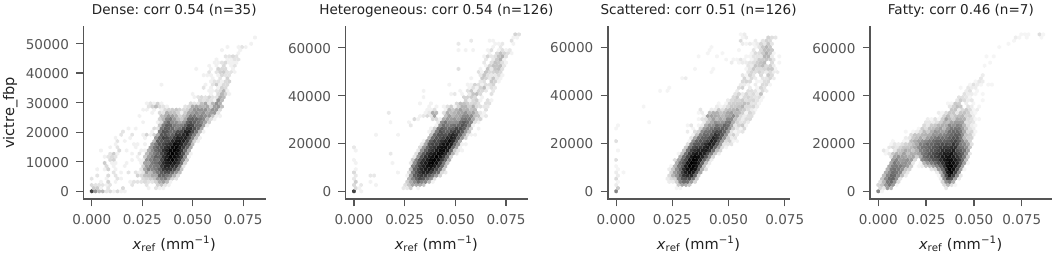}
\caption{\textbf{Voxel values of \texttt{victre\_fbp} and $x_\mathrm{ref}$ are positively related
in every density class.} Each panel shows one test phantom per density class, with the counts shaded on a logarithmic
scale. The panel titles give the mean correlation within the breast mask over the test phantoms of each class that include
\texttt{victre\_fbp} (\NtestVFBP{} in total). \texttt{victre\_fbp} is shown in its stored 16-bit units.}
\end{figure}

\begin{figure}[!htp]
\centering
\includegraphics[width=0.62\textwidth]{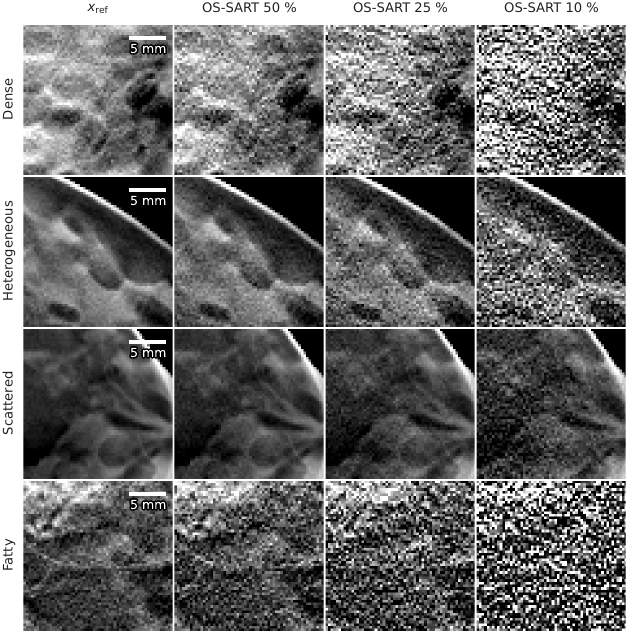}
\caption{\textbf{Calcification clusters are not visible on the \PixelMM\,mm grid.} One cluster from each
density class is shown in $x_\mathrm{ref}$ and in OS-SART at 50, 25 and 10\,\% dose. Each row uses one display window,
and the scale bars are 5\,mm.}
\end{figure}

\begin{figure}[!htp]
\centering
\includegraphics[width=\textwidth]{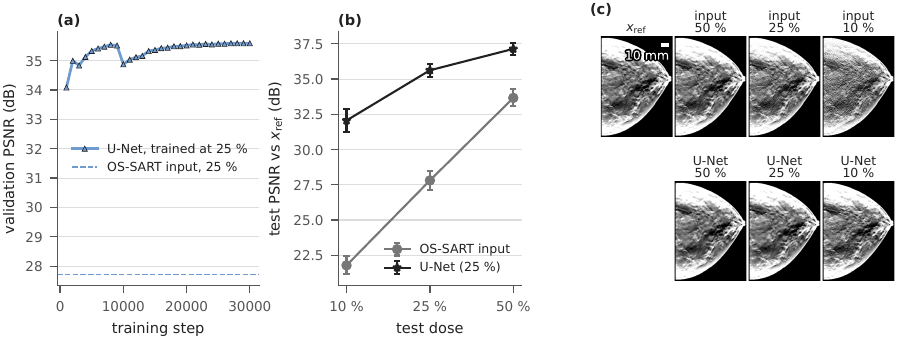}
\caption{\textbf{The supervised U-Net improves on its OS-SART input at every test dose.}
(a) Validation PSNR against training step for the network trained at 25\,\% dose. The dashed line shows the
PSNR of its OS-SART input. (b) Test PSNR against test dose for the input and the network, as mean
$\pm$ s.d. over the \NTest{} test phantoms. (c) One slice of test phantom \ExPatient{} (\ExDensity) in
$x_\mathrm{ref}$, in the OS-SART input and in the network output at each test dose. All images use one display
window, and the scale bar is 10\,mm.}
\end{figure}


\begin{thebibliography}{99}
\small
\bibitem{sechopoulos2013a}
Sechopoulos, I. A review of breast tomosynthesis. Part I. The image acquisition process.
\textit{Med. Phys.} \textbf{40}, 014301 (2013).

\bibitem{friedewald2014}
Friedewald, S. M. \textit{et al.} Breast cancer screening using tomosynthesis in combination with
digital mammography. \textit{JAMA} \textbf{311}, 2499--2507 (2014).

\bibitem{sechopoulos2013b}
Sechopoulos, I. A review of breast tomosynthesis. Part II. Image reconstruction, processing and
analysis, and advanced applications. \textit{Med. Phys.} \textbf{40}, 014302 (2013).

\bibitem{svahn2015}
Svahn, T. M., Houssami, N., Sechopoulos, I. \& Mattsson, S. Review of radiation dose estimates in
digital breast tomosynthesis relative to those in two-view full-field digital mammography.
\textit{Breast} \textbf{24}, 93--99 (2015).

\bibitem{sidky2009}
Sidky, E. Y. \textit{et al.} Enhanced imaging of microcalcifications in digital breast
tomosynthesis through improved image-reconstruction algorithms. \textit{Med. Phys.} \textbf{36},
4920--4932 (2009).

\bibitem{das2011}
Das, M., Gifford, H. C., O'Connor, J. M. \& Glick, S. J. Penalized maximum likelihood
reconstruction for improved microcalcification detection in breast tomosynthesis. \textit{IEEE
Trans. Med. Imaging} \textbf{30}, 904--914 (2011).

\bibitem{ertas2013}
Erta\c{s}, M., Y\i ld\i r\i m, I., Kama\c{s}ak, M. \& Akan, A. Digital breast tomosynthesis
image reconstruction using 2D and 3D total variation minimization. \textit{Biomed. Eng. Online}
\textbf{12}, 112 (2013).

\bibitem{moriakov2019}
Moriakov, N. \textit{et al.} Deep learning framework for digital breast tomosynthesis
reconstruction. In \textit{Medical Imaging 2019: Physics of Medical Imaging}, Proc. SPIE
\textbf{10948}, 1094804 (2019).

\bibitem{gao2021}
Gao, M., Fessler, J. A. \& Chan, H.-P. Deep convolutional neural network with adversarial training
for denoising digital breast tomosynthesis images. \textit{IEEE Trans. Med. Imaging} \textbf{40},
1805--1816 (2021).

\bibitem{hendriksen2020}
Hendriksen, A. A., Pelt, D. M. \& Batenburg, K. J. Noise2Inverse: self-supervised deep
convolutional denoising for tomography. \textit{IEEE Trans. Comput. Imaging} \textbf{6},
1320--1335 (2020).

\bibitem{unal2024}
\"{U}nal, M. O., Erta\c{s}, M. \& Y\i ld\i r\i m, I. Proj2Proj: self-supervised low-dose CT
reconstruction. \textit{PeerJ Comput. Sci.} \textbf{10}, e1849 (2024).

\bibitem{buda2021}
Buda, M. \textit{et al.} A data set and deep learning algorithm for the detection of masses and
architectural distortions in digital breast tomosynthesis images. \textit{JAMA Netw. Open}
\textbf{4}, e2119100 (2021).

\bibitem{mccollough2017}
McCollough, C. H. \textit{et al.} Low-dose CT for the detection and classification of metastatic
liver lesions: results of the 2016 Low Dose CT Grand Challenge. \textit{Med. Phys.} \textbf{44},
e339--e352 (2017).

\bibitem{moen2021}
Moen, T. R. \textit{et al.} Low-dose CT image and projection dataset. \textit{Med. Phys.}
\textbf{48}, 902--911 (2021).

\bibitem{leuschner2021}
Leuschner, J., Schmidt, M., Baguer, D. O. \& Maass, P. LoDoPaB-CT, a benchmark dataset for
low-dose computed tomography reconstruction. \textit{Sci. Data} \textbf{8}, 109 (2021).

\bibitem{dersarkissian2019}
Der Sarkissian, H. \textit{et al.} A cone-beam X-ray computed tomography data collection designed
for machine learning. \textit{Sci. Data} \textbf{6}, 215 (2019).

\bibitem{kiss2023}
Kiss, M. B., Coban, S. B., Batenburg, K. J., van Leeuwen, T. \& Lucka, F. 2DeteCT, a large 2D
expandable, trainable, experimental computed tomography dataset for machine learning.
\textit{Sci. Data} \textbf{10}, 576 (2023).

\bibitem{eulig2024}
Eulig, E., Ommer, B. \& Kachelrie\ss, M. Benchmarking deep learning-based low-dose CT image
denoising algorithms. \textit{Med. Phys.} \textbf{51}, 8776--8788 (2024).

\bibitem{badano2018}
Badano, A. \textit{et al.} Evaluation of digital breast tomosynthesis as replacement of full-field
digital mammography using an in silico imaging trial. \textit{JAMA Netw. Open} \textbf{1},
e185474 (2018).

\bibitem{badal2009}
Badal, A. \& Badano, A. Accelerating Monte Carlo simulations of photon transport in a voxelized
geometry using a massively parallel graphics processing unit. \textit{Med. Phys.} \textbf{36},
4878--4880 (2009).

\bibitem{graff2016}
Graff, C. G. A new, open-source, multi-modality digital breast phantom. In \textit{Medical Imaging
2016: Physics of Medical Imaging}, Proc. SPIE \textbf{9783}, 978309 (2016).

\bibitem{clark2013}
Clark, K. \textit{et al.} The Cancer Imaging Archive (TCIA): maintaining and operating a public
information repository. \textit{J. Digit. Imaging} \textbf{26}, 1045--1057 (2013).

\bibitem{victre_tcia}
Badano, A. \textit{et al.} Data from The VICTRE trial: open-source, in-silico clinical trial for
evaluating digital breast tomosynthesis. \textit{The Cancer Imaging Archive}
\url{https://doi.org/10.7937/TCIA.2019.ho23nxaw} (2019).

\bibitem{victre_github}
Division of Imaging, Diagnostics, and Software Reliability, U.S. Food and Drug Administration.
VICTRE: Virtual Imaging Clinical Trial for Regulatory Evaluation. GitHub
\url{https://github.com/DIDSR/VICTRE} (accessed 9 November 2026).

\bibitem{alfaro2025}
Alfaro Vergara, C., Araya Caro, N., Mery Quiroz, D. \& Prieto Vasquez, C. In silico digital
breast tomosynthesis dataset for the comparative analysis of deep learning models in tumor
segmentation. \textit{J. Imaging Inform. Med.} \textbf{39}, 1519--1535 (2026).

\bibitem{wiedeman2025}
Wiedeman, C. \textit{et al.} T-SYNTH: a knowledge-based dataset of synthetic breast images.
\textit{Mach. Learn. Biomed. Imaging} \textbf{2025} (MICCAI Open Data), 833--847 (2025).

\bibitem{sharma2019}
Sharma, D. \textit{et al.} Technical note: in silico imaging tools from the VICTRE clinical trial.
\textit{Med. Phys.} \textbf{46}, 3924--3928 (2019).

\bibitem{svalkvist2010}
Svalkvist, A. \& B\aa th, M. Simulation of dose reduction in tomosynthesis. \textit{Med. Phys.}
\textbf{37}, 258--269 (2010).

\bibitem{vanaarle2016}
van Aarle, W. \textit{et al.} Fast and flexible X-ray tomography using the ASTRA toolbox.
\textit{Opt. Express} \textbf{24}, 25129--25147 (2016).

\bibitem{andersen1984}
Andersen, A. H. \& Kak, A. C. Simultaneous algebraic reconstruction technique (SART): a superior
implementation of the ART algorithm. \textit{Ultrason. Imaging} \textbf{6}, 81--94 (1984).

\bibitem{wang2004}
Wang, G. \& Jiang, M. Ordered-subset simultaneous algebraic reconstruction techniques (OS-SART).
\textit{J. X-Ray Sci. Technol.} \textbf{12}, 169--177 (2004).

\bibitem{harris2020}
Harris, C. R. \textit{et al.} Array programming with NumPy. \textit{Nature} \textbf{585}, 357--362 (2020).

\bibitem{dataset}
Ba\c{s}ak, Y. T., \"{U}nal, M. O., Erta\c{s}, M. \& Y{\i}ld{\i}r{\i}m, \.{I}. VICTRE-Paired.
\textit{Hugging Face} https://doi.org/10.57967/hf/12225 (2026).

\bibitem{wang2004ssim}
Wang, Z., Bovik, A. C., Sheikh, H. R. \& Simoncelli, E. P. Image quality assessment: from error
visibility to structural similarity. \textit{IEEE Trans. Image Process.} \textbf{13}, 600--612
(2004).

\bibitem{sechopoulos2007}
Sechopoulos, I., Suryanarayanan, S., Vedantham, S., D'Orsi, C. J. \& Karellas, A. Scatter
radiation in digital tomosynthesis of the breast. \textit{Med. Phys.} \textbf{34}, 564--576
(2007).

\bibitem{zhao2008}
Zhao, B. \& Zhao, W. Three-dimensional linear system analysis for breast tomosynthesis.
\textit{Med. Phys.} \textbf{35}, 5219--5232 (2008).

\bibitem{feldkamp1984}
Feldkamp, L. A., Davis, L. C. \& Kress, J. W. Practical cone-beam algorithm. \textit{J. Opt. Soc.
Am. A} \textbf{1}, 612--619 (1984).

\bibitem{sidky2008}
Sidky, E. Y. \& Pan, X. Image reconstruction in circular cone-beam computed tomography by
constrained, total-variation minimization. \textit{Phys. Med. Biol.} \textbf{53}, 4777--4807
(2008).

\bibitem{barrett2004}
Barrett, H. H. \& Myers, K. J. \textit{Foundations of Image Science} (Wiley, 2004).

\bibitem{ronneberger2015}
Ronneberger, O., Fischer, P. \& Brox, T. U-Net: convolutional networks for biomedical image
segmentation. In \textit{Medical Image Computing and Computer-Assisted Intervention -- MICCAI
2015}, Lecture Notes in Computer Science \textbf{9351}, 234--241 (Springer, 2015).

\bibitem{paszke2019}
Paszke, A. \textit{et al.} PyTorch: an imperative style, high-performance deep learning library.
In \textit{Advances in Neural Information Processing Systems} \textbf{32}, 8024--8035 (2019).

\bibitem{loshchilov2019}
Loshchilov, I. \& Hutter, F. Decoupled weight decay regularization. In \textit{International
Conference on Learning Representations} (2019).

\bibitem{vanderwalt2014}
van der Walt, S. \textit{et al.} scikit-image: image processing in Python. \textit{PeerJ} \textbf{2},
e453 (2014).

\bibitem{kim2023}
Kim, H. \& Champley, K. Differentiable forward projector for X-ray computed tomography. In
\textit{ICML 2023 Workshop on Differentiable Almost Everything}, arXiv:2307.05801 (2023).

\bibitem{vanaarle2015}
van Aarle, W. \textit{et al.} The ASTRA Toolbox: a platform for advanced algorithm development in
electron tomography. \textit{Ultramicroscopy} \textbf{157}, 35--47 (2015).

\end{thebibliography}
\end{document}